\documentclass[11pt]{amsart}

\usepackage[margin=1.15in]{geometry}
\usepackage{graphicx}
\usepackage{url}
\usepackage{amsmath, amssymb, amsthm}
\usepackage{enumerate}
\usepackage{tikz}
\usetikzlibrary{calc,arrows.meta, positioning}
\usepackage[colorlinks=true,linkcolor=blue!50!black,citecolor=blue!50!black,urlcolor=blue!50!black]{hyperref}
\definecolor{SimplexBlue}{HTML}{3A76C4}
\definecolor{BarHZero}{HTML}{3976C4}
\definecolor{BarHOne}{HTML}{D74A42}
\definecolor{BarHTwo}{HTML}{3E9A78}
\definecolor{BarHThree}{HTML}{8254B6}
\definecolor{BarHFour}{HTML}{DB8A2E}

\DeclareMathOperator{\At}{At}
\DeclareMathOperator{\PreSch}{\mathbf{PreSch}}
\DeclareMathOperator{\Sch}{\mathbf{Sch}}

\newcommand{\F}{\mathcal{F}}

\theoremstyle{plain}
\newtheorem{theorem}{Theorem}[section]
\newtheorem{lemma}[theorem]{Lemma}
\newtheorem{proposition}[theorem]{Proposition}
\newtheorem{corollary}[theorem]{Corollary}
\theoremstyle{definition}
\newtheorem{definition}[theorem]{Definition}
\newtheorem{example}[theorem]{Example}
\theoremstyle{remark}
\newtheorem{remark}[theorem]{Remark}

\begin{document}

\title{A Topological Approach to Modeling Knowledge States}

\author{Cam McLeman}
\address{University of Michigan--Flint, USA}
\email{mclemanc@umich.edu}

\author{Kristin Umland}
\address{Illustrative Mathematics, USA}
\email{kristin@illustrativemathematics.org}


\begin{abstract}
A standard tool for representing knowledge in a domain is a directed graph in
which vertices represent units of understanding and edges encode relationships
between them. While useful in many contexts, cognitive science provides
empirically-supported theories of learning suggesting that clusters of
smaller grain-size knowledge components can cohere into higher-order concepts
or skills, a structure that a directed graph alone does not obviously capture.

In this paper, we augment a directed graph with a nested hierarchy of clusters
of vertices, each of which can be treated as a single unit of knowledge once an
appropriate threshold of learning has been reached. This data structure is
designed to formalize both models of \emph{knowledge states} and the many
existing \emph{knowledge frameworks} used in educational settings. It provides
a way to model the \emph{conceptual discontinuities} described by Carey and the
hierarchical nature of knowledge components in the Knowledge-Learning-Instruction
framework, as well as the sometimes arbitrary clustering of learning objectives
in any knowledge framework. The resulting structure is deliberately flexible,
permitting diverse interpretations of vertices, their relationships, and
knowledge clustering, e.g., those seen in individual learning
progressions, standards documents, or large-scale curriculum frameworks.

After developing the theoretical underpinnings of this model, we illustrate the machinery on a neighborhood of \emph{The Living Map}, an ongoing effort to map K-12 mathematics with more specificity than existing frameworks. As a proof of
concept, we use persistent homology to summarize simulated patterns of student
mastery and explore how such summaries might eventually support assessment
and targeted instruction. The diagnostic value of this approach remains to
be established empirically.

\end{abstract}

\maketitle

\section{Introduction}

A standard mathematical tool for representing knowledge in a domain is a directed graph in which each vertex represents a unit of understanding and directed edges encode relationships between them.  For example, it is common to envision the contents of a mathematics textbook as being an axiomatically-developed sequence of definitions and theorems, organized by the author as a path for the reader to follow from start to finish.  While a directed graph serves as an effective way of organizing logical prerequisites in a formal development of mathematics, current theories of cognitive science highlight how this falls short of modeling how students develop concepts and skills over time; over the course of a semester or year, students do not simply walk from one vertex to the next along a prescribed learning pathway.  We recall some of this theory before building our replacement model.

\begin{definition}
    A \emph{knowledge state} is an individual's knowledge of the domain at a point in time.
\end{definition}
There are several empirically-based theories of cognition that suggest that layers of additional structure are needed to accurately model knowledge states, and especially changes to knowledge states (i.e., learning). In \textit{The Origin of Concepts}, Susan Carey \cite{Carey} lays out the necessary structural characteristics of any theory of conceptual development. First, it must specify the innate primitive mental representations that concepts are built from; second, it must characterize the ways in which a learner's intermediate knowledge state differs from a particular more advanced state; and third, it must characterize the processes through which one state is transformed into another. Carey also lays out evidence that conceptual development, or a transition from one knowledge state to another, sometimes involves ``discontinuities'' between a given conceptual system and a subsequent one.  
These so-called discontinuities include instances where
\begin{enumerate}
\item two or more ontologically distinct entities coalesce into a single concept in a
later representational system; and
\item a single concept differentiates into two or more distinct concepts in a later
representational system.
\end{enumerate}

We will adopt some of the language from the Knowledge-Learning-Instruction (KLI) framework, which calls a ``unit of knowledge'' a \emph{knowledge component} (KC).  Knowledge components will serve as the vertices of our directed graphs.  Here we adopt a slightly generalized definition from that of \cite{KLI}:

 \begin{definition}
 A \emph{knowledge component} is an acquired unit of cognitive function or structure that can be inferred from relevant behavior, such as performance on a set of related tasks or observation of performance in an appropriate context.
 \end{definition}
 
 In the KLI framework, knowledge components are hierarchical, so that knowledge components are defined as the smallest empirically-assessable atoms of understanding \emph{relative} to some assumed level of mastery of prerequisite knowledge. The example used in \cite{KLI} to illustrate this kind of hierarchy is that sentence comprehension relies on word identification, which, in turn, relies on letter recognition. To distinguish levels in the hierarchy, we will refer to the identification of the word ``CAT'' as a \emph{higher-order} knowledge component than the recognition of the letters ``C'', ``A'' and ``T''.  

 A standard directed graph model of knowledge is to take knowledge components as the vertices, where edges can represent different kinds of relationships between knowledge components. For example, a directed edge between knowledge components might in one context indicate one vertex being a logical precursor to another, but in another context we would include an edge when there is an empirically observed dependency during conceptual development. The edges in a directed graph can represent relationships between knowledge components at the same level of the hierarchy, but it is unclear how to represent the relationships between knowledge components at different levels of the hierarchy. 
 
It is the goal of this paper to construct a mathematical representation of knowledge states that is flexible enough to accommodate both Carey's notion of conceptual discontinuities and the hierarchical nature of knowledge components described in \cite{KLI}, but also rigid enough to be machine readable for the purposes of deployment and empirical evaluation. We call the structure that does this a \emph{knowledge frame} (Definition \ref{def:knowledge_frame}), an augmentation of a directed acyclic graph with a nested hierarchy of sets. The quotient and expansion operations provide formal analogues of the two types of conceptual discontinuity described by Carey (Theorems \ref{thm:laminar-quotients} and \ref{thm:expansion}, respectively).
 
 \begin{definition}
     A \emph{knowledge framework} is a written description of a set of knowledge components. A knowledge framework can include prerequisite relationships between knowledge components and/or specifications of how subsets of these knowledge components cluster together.
 \end{definition}
 \noindent Knowledge frameworks found in practice include well-articulated learning standards, learning progressions, assessment frameworks, or learning goals for a lesson, unit, or curriculum. For example, standards documents often have a nested structure where a domain (like ``Algebra'') contains clusters of standards (like ``Reasoning with equations and inequalities'') that contain individual standards (like ``Solve systems of equations''). Standards themselves are often broken down into smaller concepts and skills. One might break apart ``Solve systems of equations'' into ``Solve a system of equations using substitution'' and ``Solve a system of equations using elimination,'' or alternatively into ``Solve systems of equations with rational coefficients'' and ``Solve systems of equations with at least one non-rational coefficient''.  A further step could be to take the common refinement of these two decompositions so that we have
 \begin{itemize}
     \item {``Solve systems of equations with rational coefficients using substitution.''}
     \item {``Solve systems of equations with rational coefficients using elimination.''}
     \item {``Solve systems of equations with irrational coefficients using substitution.''}
     \item {``Solve systems of equations with irrational coefficients using elimination.''}
 \end{itemize}
 While this refinement is logical, in practice standards are typically not written this expansively. Standards written to be human-readable often omit detail to enhance comprehensibility, since an expert in the domain would automatically understand that ``Solve a system of equations'' includes the four sub-types listed. However, a machine-facing database requires specificity. A principal goal of this article is to provide the theoretical framework for the construction of \emph{The Living Map}, a knowledge framework that will contain hundreds of thousands or millions of knowledge components that, over time, will represent the greatest possible refinement of the concepts and skills described by existing knowledge frameworks for K--12 mathematics. The result is a framework that could be used to model knowledge in any academic domain.

\subsection{Overview of Article}

 \emph{The Living Map Project} is an ongoing effort to map the domain of K--12 mathematics into a universal knowledge framework against which other knowledge frameworks can be benchmarked.  Of principal importance to this goal is the ``atomicity'' of knowledge components included in \emph{The Living Map} as measured through the empirical lens of assessability.  That is, we need to distinguish two knowledge components precisely when there is an assessment that would allow us to conclude that a student has acquired one but not the other.  For example, since we empirically observe students who can reliably graph equations of the form $y=mx+b$ but not graph equations of the form $y-b=mx$, these must be different knowledge components and thus should be represented by different vertices in \emph{The Living Map}.  Edges and higher-order clusters (called \emph{schemas} in Definition \ref{def:schema}) can then encode relationships between knowledge components in any of the types of knowledge frameworks listed above.

Section \ref{sec:frames} formally defines \emph{knowledge frames} and rigorously establishes the closure and order-independence properties needed for the proposed modeling operations.  In particular, we wish to encode the process of learning in which a student reaches a threshold of understanding for a related cluster of knowledge components (a schema), where the knowledge components within a cluster coalesce into a single, higher-order knowledge component that reflects the student's new understanding.  This consolidation, which is accomplished through a quotient operation, can represent both Carey's notion of conceptual discontinuity and hierarchy of knowledge components in the KLI framework.  It can also represent more arbitrary groupings in a knowledge framework as long as some basic structural requirements are met.  The formal theory requires some care, and so the principal theoretical contributions are axiomatizing properties, which ensure that this quotient operation is well-defined and order-independent, and that the class of \emph{knowledge frames} satisfying these conditions is closed under arbitrary iterated quotients (Theorem~\ref{thm:laminar-quotients}) and expansions (Theorem~\ref{thm:expansion}).

In Section \ref{sec:application} we illustrate one of many potential applications of this framework, with a numerical simulation given as a proof of concept in Section \ref{sec:proof}.  We demonstrate that by attaching a simplicial complex to a knowledge frame and equipping it with a filtration that models a student's evolving understanding as a function of time, we can bring to bear the tools of data science to study this evolution.  We show in particular how ideas from topological data analysis (specifically, that of \emph{persistent homology}) might be able to model metaphorical `holes in understanding' as more literal holes in the topological sense. 

\section{Schemas and frames}\label{sec:frames}

\subsection{Components of the Model}

Our goal is to augment the classical paradigm of a directed graph with structures that allow us to better meet the modeling goals described in the introduction.  For this section, while we keep the goals of specifying and modeling knowledge components and the relationships between them close at hand, we will approach this question through a formalistic lens.  In particular, we start with a fixed directed graph $G=(V,E)$ whose vertices $V$ represent knowledge components, and whose directed edges $E$ represent relationships between them.  As in the introduction, we do not have a singular interpretation for $V$ and $E$ in mind -- the grain size of knowledge components represented by $V$ and the type of relationships represented by $E$ are to be specified in the interpretation of a particular model.  

The only additional mathematical hypothesis we will assume is that the resulting directed graph is \emph{acyclic}. If one interprets the directed edges as specifying a prerequisite relationship between two KCs, it is undesirable to have two vertices be prerequisite to each other, and likewise for longer cycles. In fact, much of the justification for the structure that we develop is to ensure that in cases where one would like to interpret the directed edges as indicating some type of prerequisite relationship, the model behaves as expected. We will use the language of ``prerequisites'' throughout to emphasize the importance of this interpretation and to reinforce intuition about the model as we develop it.

\subsection{Schemas and Frames}

Let $G=(V,E)$ be a finite directed acyclic graph (DAG).  Let $\prec$ denote the transitive closure of the directed edge relation in $G$, so $x \prec y$ exactly when there is a directed path
$x \to \cdots \to y$.  We call $\prec$ a \emph{precedence relation}, $x$ a \emph{predecessor} of $y$, and $y$ a \emph{successor} of $x$. We begin by defining a large syntactic universe of finite, inductively-constructed objects over $G$.  

\begin{definition}\label{def:PreSch}
The set $\PreSch$ ($=\!\!\PreSch_G$) of \emph{pre-schemas} over $G$ is the smallest set of sets satisfying:
\begin{enumerate}[(S1)]
  \item If $v\in V$, then $v\in \PreSch$.  We call these the \emph{atomic} pre-schemas.
  \item If $A$ is a finite nonempty set of pre-schemas, then $A\in\PreSch$.
\end{enumerate}
\end{definition}

We remark that axiom (S2) is the mechanism that enables clusters of vertices to be viewed as elements of independent interest.  With some additional structure, this enables the interpretation of a cluster of knowledge components coalescing into a single knowledge component of a higher order once a predetermined threshold of understanding is reached.  

\begin{example}\label{ex:FirstExample}
Let $G$ be the DAG with $V=\{a,b,c\}$ and $E=\{(a,b),(b,c)\}$. We can visualize it by representing elements of $V$ as dots and the elements of $E$ as arrows between them. 

\begin{figure}[!ht]
\centering
\begin{tikzpicture}[>=Stealth, node distance=2cm]

\node (a1) at (0,0) {$\bullet$};
\node[below=4pt of a1] {$a$};

\node (b1) at (2,0) {$\bullet$};
\node[below=4pt of b1] {$b$};

\node (c1) at (4,0) {$\bullet$};
\node[below=4pt of c1] {$c$};

\draw[->] (a1) -- (b1);
\draw[->] (b1) -- (c1);
\end{tikzpicture}
\end{figure}

Consider the three pre-schemas
\[
\sigma_1=\{\{a,b,c\}\},\qquad \sigma_2=\{a,b,c\},\qquad \sigma_3=\{a,\{a,b\},\{a,b,c\}\}.
\]  We can visualize them by indicating sets with dotted lines around the elements within the sets.  

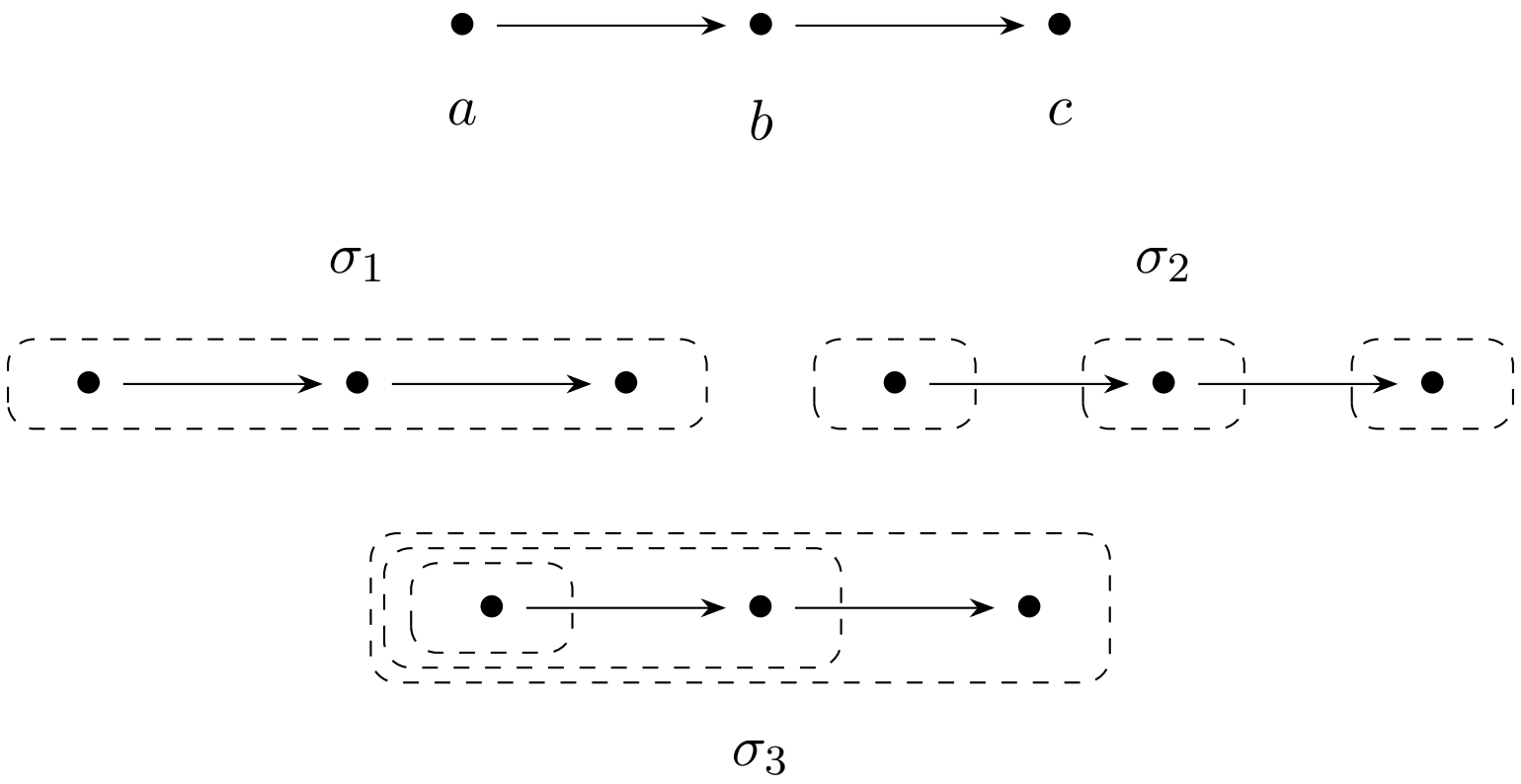
\begin{figure}[!ht]
\centering
\begin{tikzpicture}[>=Stealth, node distance=2cm,xscale=.9]

\node (a2) at (0,0) {$\bullet$};
\node[below=4pt of a2] {};

\node (b2) at (2,0) {$\bullet$};
\node[below=4pt of b2] {};

\node (c2) at (4,0) {$\bullet$};
\node[below=4pt of c2] {};

\draw[->] (a2) -- (b2);
\draw[->] (b2) -- (c2);

\draw[dashed, rounded corners=5pt]  ($(a2)+(-0.6,-0.3)$) rectangle ($(c2)+(0.6,0.3)$);

\node at (2,.8) {$\sigma_1$};

\node (a2) at (6,0) {$\bullet$};
\node[below=4pt of a2] {};

\node (b2) at (8,0) {$\bullet$};
\node[below=4pt of b2] {};

\node (c2) at (10,0) {$\bullet$};
\node[below=4pt of c2] {};

\draw[->] (a2) -- (b2);
\draw[->] (b2) -- (c2);

\draw[dashed, rounded corners=5pt]  ($(a2)+(-0.6,-0.3)$) rectangle ($(a2)+(0.6,0.3)$);
\draw[dashed, rounded corners=5pt]  ($(b2)+(-0.6,-0.3)$) rectangle ($(b2)+(0.6,0.3)$);
\draw[dashed, rounded corners=5pt]  ($(c2)+(-0.6,-0.3)$) rectangle ($(c2)+(0.6,0.3)$);

\node at (8,.8) {$\sigma_2$};

\begin{scope}[shift={(-9,-1.5)}]
\node (a1) at (12,0) {$\bullet$};
\node[below=4pt of a1] {};

\node (b1) at (14,0) {$\bullet$};
\node[below=4pt of b1] {};

\node (c1) at (16,0) {$\bullet$};
\node[below=4pt of c1] {};

\draw[->] (a1) -- (b1);
\draw[->] (b1) -- (c1);

\draw[dashed, rounded corners=5pt]  ($(a1)+(-0.6,-0.3)$) rectangle ($(a1)+(0.6,0.3)$);
\draw[dashed, rounded corners=5pt]  ($(a1)+(-0.8,-0.4)$) rectangle ($(b1)+(0.6,0.4)$);

\draw[dashed, rounded corners=5pt]  ($(a1)+(-0.9,-0.5)$) rectangle ($(c1)+(0.6,0.5)$);

\node at (14,-1) {$\sigma_3$};

\end{scope}
\end{tikzpicture}
\caption{Three distinct pre-schemas on the same graph}
\end{figure}
We might interpret $\sigma_1$ as representing the idea that these three KCs bundle together as a single cluster, $\sigma_2$ that these are three separate KCs with learning dependencies, and $\sigma_3$ that the three KCs form a gradually expanding set of ideas.  Different knowledge frameworks might make different choices in organizing these knowledge components into schemas.
\end{example}

\begin{remark}
The construction in Definition \ref{def:PreSch} models that of the family of hereditarily finite sets over a set of \emph{ur-elements} (in this case, the set of vertices $V$ of $G$).  Letting $\mathcal{P}$ denote the power set operation, an alternate construction of $\PreSch_G$ proceeds inductively by setting 
\begin{align*}
V_0=V,\qquad V_{n+1}=V\cup (\mathcal{P}(V_n)\setminus\{\emptyset\}),\quad\text{ and }\quad \PreSch_G:=\bigcup_{n=0}^\infty V_n.
\end{align*}
We note in passing that this also provides a convenient notion of the \emph{rank} of a pre-schema $\sigma\in\PreSch$, i.e., the least $n$ such that $\sigma\in V_n$.

One could avoid atoms/ur-elements and achieve a framework in which every object is a set by treating the singleton sets $\{v\}$ (rather than the vertices themselves) as the base-level pre-schemas. For our purposes, however, it is convenient to have the vertices themselves be elements of both $G$ and $\PreSch_G$, and also of the eventual simplicial complexes we build out of $\PreSch_G$.  
\end{remark}

\begin{definition}
We define the set of \emph{atoms} $\At(\sigma)$ of a pre-schema $\sigma\in\PreSch_G$ inductively:
\begin{itemize}
\item If $\sigma=v\in \PreSch_G$ is atomic, then $\At(\sigma):=\{v\}$.
\item Otherwise,
\[
\At(\sigma) := \bigcup_{\tau\in\sigma} \At(\tau).
\]
\end{itemize}
\end{definition}

\begin{example}\label{ex:atomicExample}
Recalling the notation of Example \ref{ex:FirstExample},
the following are all pre-schemas over $G$:
\begin{align*}
\sigma_1&=b\qquad \sigma_2=\{a,c,\{a,c\}\}\qquad \sigma_3=\{\sigma_1,\sigma_2\}
\end{align*}
We have $\At(\sigma_1)=\{b\}$, $\At(\sigma_2)=\{a,c\}$, and $\At(\sigma_3)=\{a,b,c\}$.  
\end{example}

For \emph{The Living Map Project}, the goal is to include atomic knowledge components that are as specific and precise as possible, but in another knowledge framework (e.g., 6th grade standards), the atoms refer to its smallest grain size knowledge components.

Next, we extend the precedence relation $\prec$ on $G$ to a relation on all of $\PreSch_G$ by declaring that one pre-schema precedes another whenever some atom of the first precedes at least one atom of the second.

\begin{definition}[Precedence of pre-schemas]
\label{def:PreSchRelation}\label{def:schema-ancestor}
Let $G=(V,E)$ be a DAG, and let
$\sigma,\tau\in\PreSch_G$. We define
\[
\sigma\prec_{\PreSch}\tau
\]
if and only if there exist
\(u\in\At(\sigma)\) and 
\(v\in\At(\tau)\setminus\At(\sigma)\)
such that $u\prec_G v$.
\end{definition}

Since $\prec_{\PreSch}$ naturally extends the relation $\prec$ on $G$, we will often simply use $\prec$ for this pre-schema relation as well.

Depending on one's interpretation of a prerequisite, this loosely says that if you must address $u$ before $v$, then a bundle of vertices containing $u$ should be addressed before completing any bundle of vertices containing $v$ but not $u$.  In practice, adding a Bayesian structure enables much more nuanced interpretations of a ``prerequisite relationship'' between non-atomic pre-schemas. 

\begin{example}\label{ex:pre-schemaExample}
Consider the following pre-schemas over $G$:
\begin{align*}
\sigma_1&=b\qquad \sigma_2=\{a,c,\{a,c\}\}\qquad \sigma_3=\{\sigma_1,\sigma_2\}
\end{align*}
Applying Definition \ref{def:schema-ancestor}, we have that $\sigma_1\prec \sigma_2$ and $\sigma_2\prec \sigma_3$. We also have $\sigma_2\prec \sigma_1$.
\end{example}

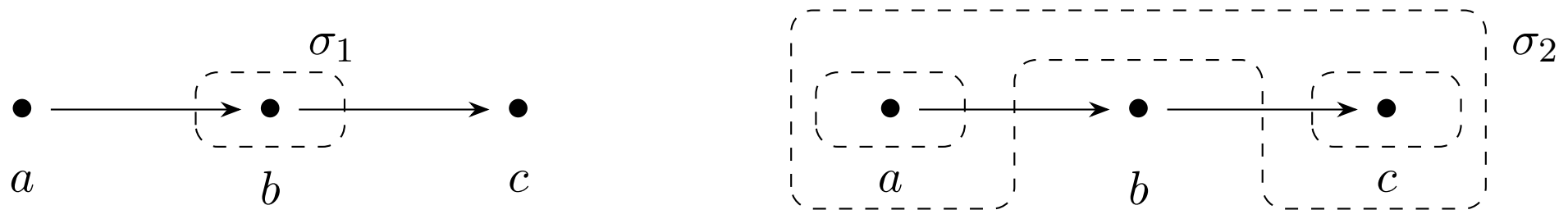
\begin{figure}[!ht]
\centering
\begin{tikzpicture}[>=Stealth, node distance=2cm]

\node (a1) at (0,0) {$\bullet$};
\node[below=4pt of a1] {$a$};

\node (b1) at (2,0) {$\bullet$};
\node[below=4pt of b1] {$b$};

\node (c1) at (4,0) {$\bullet$};
\node[below=4pt of c1] {$c$};

\draw[->] (a1) -- (b1);
\draw[->] (b1) -- (c1);

\draw[dashed, rounded corners=5pt]  ($(b1)+(-0.6,-0.3)$) rectangle ($(b1)+(0.6,0.3)$);
\node at (2.5,.5) {$\sigma_1$};

\node (a2) at (7,0) {$\bullet$};
\node[below=4pt of a2] {$a$};

\node (b2) at (9,0) {$\bullet$};
\node[below=4pt of b2] {$b$};

\node (c2) at (11,0) {$\bullet$};
\node[below=4pt of c2] {$c$};

\draw[->] (a2) -- (b2);
\draw[->] (b2) -- (c2);

\draw[dashed, rounded corners=5pt]  ($(a2)+(-0.6,-0.3)$) rectangle ($(a2)+(0.6,0.3)$);

\draw[dashed, rounded corners=5pt]  ($(c2)+(-0.6,-0.3)$) rectangle ($(c2)+(0.6,0.3)$);

\draw[dashed, rounded corners=5pt] ($(a2)+(-0.8,-0.8)$) -- ++(0,1.6) -- ($(c2)+(.8,.8)$) -- ++(0,-1.6) -- ($(c2)+(-1,-.8)$) -- ++(0,1.2) -- ++(-2,0) -- ++(0,-1.2) -- cycle;

\node at (12.2,.5) {$\sigma_2$};

\end{tikzpicture}
\caption{$\prec_{\PreSch_G}$ is not acyclic}
\end{figure}

This example illustrates that while we assume $G$ to be acyclic, the induced relation $\prec_{\PreSch_G}$ is not automatically acyclic since we have both $\sigma_1\prec_{\PreSch_G}\sigma_2$ and $\sigma_2\prec_{\PreSch_G}\sigma_1$.

If we interpret the directed edges as prerequisite relationships, then the pathology of this example arises because $b$ is both the predecessor of one atom of $\sigma_2$ and a successor of another. We can fix this pathology by replacing $\sigma_2$ with ${\sigma_2}'$ containing the prerequisite chain $a\prec b\prec c$: 

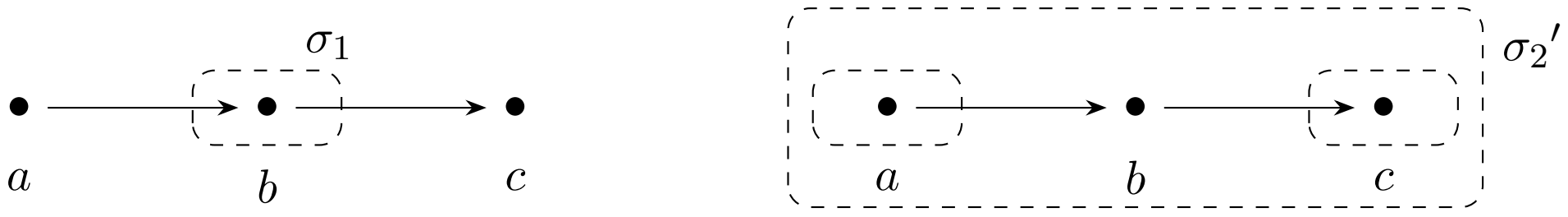
\begin{figure}[!ht]
\centering
\begin{tikzpicture}[>=Stealth, node distance=2cm]

\node (a1) at (0,0) {$\bullet$};
\node[below=4pt of a1] {$a$};

\node (b1) at (2,0) {$\bullet$};
\node[below=4pt of b1] {$b$};

\node (c1) at (4,0) {$\bullet$};
\node[below=4pt of c1] {$c$};

\draw[->] (a1) -- (b1);
\draw[->] (b1) -- (c1);

\draw[dashed, rounded corners=5pt]  ($(b1)+(-0.6,-0.3)$) rectangle ($(b1)+(0.6,0.3)$);
\node at (2.5,.5) {$\sigma_1$};

\node (a2) at (7,0) {$\bullet$};
\node[below=4pt of a2] {$a$};

\node (b2) at (9,0) {$\bullet$};
\node[below=2pt of b2] {$b$};

\node (c2) at (11,0) {$\bullet$};
\node[below=4pt of c2] {$c$};

\draw[->] (a2) -- (b2);
\draw[->] (b2) -- (c2);

\draw[dashed, rounded corners=5pt]  ($(a2)+(-0.6,-0.3)$) rectangle ($(a2)+(0.6,0.3)$);

\draw[dashed, rounded corners=5pt]  ($(c2)+(-0.6,-0.3)$) rectangle ($(c2)+(0.6,0.3)$);

\draw[dashed, rounded corners=5pt] ($(a2)+(-0.8,-0.8)$) rectangle ($(c2)+(.8,.8)$);

\node at (12.2,.5) {${\sigma_2}'$};

\end{tikzpicture}
\caption{$\sigma_1 \prec {\sigma_2}'$ but ${\sigma_2}' \nprec \sigma_1$}
\end{figure}
We can avoid this type of pathology completely by restricting our attention to pre-schemas that are \emph{convex}.

\begin{definition}[Convex subset]
A subset $C \subseteq V$ is \emph{convex} (with respect to $\prec$) if
whenever $x,y\in C$ and $x\prec z\prec y$ for some $z\in V$, then $z\in C$.  We say that a pre-schema $\sigma\in \PreSch$ is convex if $\At(\sigma)$ is convex.
\end{definition}

\begin{definition}[Schemas]\label{def:schema}
A convex non-empty pre-schema $\sigma$ is called a \emph{schema}.  We write $\Sch$ ($=\Sch_G$) for the set of schemas over $G$.  Note that the atomic pre-schemas are vacuously convex, hence atomic schemas as well.
\end{definition}

\begin{example}
In Example \ref{ex:pre-schemaExample}, $\sigma_1$ is a schema, but $\sigma_2$ is not convex and hence not a schema.    
\end{example}

\noindent Even restricting to schemas does not guarantee acyclicity.  

\begin{example}\label{Ex:Crossing}
Consider $G=(V,E)$ with $V=\{a,b,c,d\}$ and $E=\{(a,c),(b,d)\}$, and the two schemas $\sigma_1=\{a,d\}$ and $\sigma_2=\{b,c\}$.  Then we again have both $\sigma_1\prec_{\PreSch}\sigma_2$ and $\sigma_2\prec_{\PreSch}\sigma_1$.

\end{example}

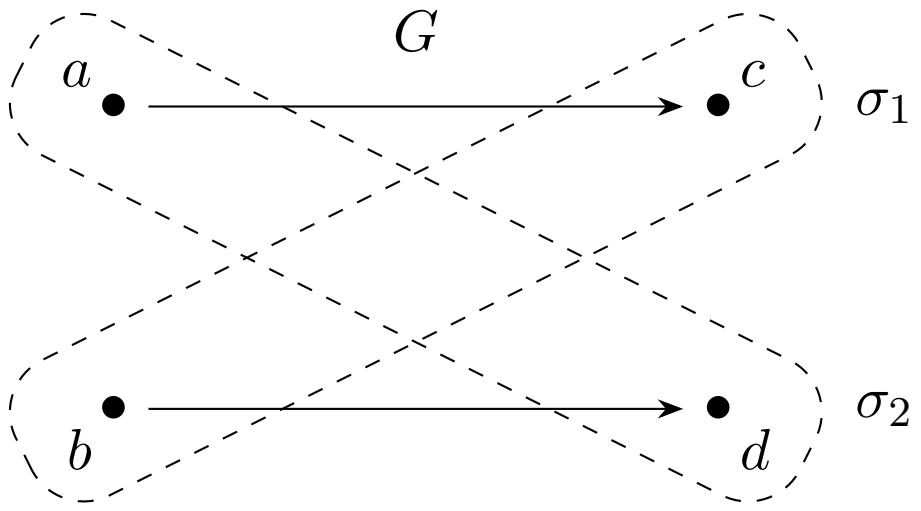
\begin{figure}[!ht]
\centering
\begin{tikzpicture}[>=Stealth, node distance=2cm]

\node (a1) at (-2,1) {$\bullet$};
\node[above left=-9pt of a1] {$a$};

\node (b1) at (-2,-1) {$\bullet$};
\node[below left=-9pt of b1] {$b$};

\node (c1) at (2,1) {$\bullet$};
\node[above right=-9pt of c1] {$c$};

\node (d1) at (2,-1) {$\bullet$};
\node[below right=-9pt of d1] {$d$};

\draw[->] (a1) -- (c1);
\draw[->] (b1) -- (d1);

\begin{scope}[rotate=26.57]
\draw[dashed, rounded corners=11pt]  (-2.9,-.5) rectangle (2.9,.5);
\end{scope}

\begin{scope}[rotate=-26.57]
\draw[dashed, rounded corners=11pt]  (-2.9,-.5) rectangle (2.9,.5);
\end{scope}
\node at (0,1.5) {$G$};
\node at (3.1,1) {$\sigma_1$};
\node at (3.1,-1) {$\sigma_2$};
\end{tikzpicture}
\caption{Another pathological example in $\PreSch$}\label{Fig:Acyclity}
\end{figure}

To avoid this type of pathology, we introduce a \emph{frame}.

\begin{definition}[Frame]
Let $G=(V,E)$ be a finite DAG.  A \emph{frame} over $G$ is a subset $\mathcal{F}\subseteq \PreSch_G$ satisfying:
\begin{enumerate}[(F1)]
  \item For every $v\in V$, the atomic schema $v$ belongs to $\mathcal{F}$.
  \item If $\sigma\in\mathcal{F}$ and $\tau\in\sigma$ is non-atomic, then $\tau\in\mathcal{F}$.
  \item $\mathcal{F}$ is acyclic with respect to the relation $\prec_{\mathcal{F}} := \prec_{\mathrm{PreSch}_G}\mid_{\mathcal{F}}$.
\end{enumerate}
We refer to the schemas in $\F$ as \emph{$\F$-schemas}.
\end{definition}

\begin{remark}
Axiom (F1) says that every vertex $v$ of $G$ must be included as an $\mathcal{F}$-schema.  This is not a particularly restrictive hypothesis, for if we did not want to include a certain subset of vertices $S$ of $G$, we could just build a frame over $G-S$ instead.    
\end{remark}

\begin{remark}
Axiom (F2) requires that elements of $\F$-schemas are themselves $\F$-schemas.  It prohibits, for example, the following from being a frame:
\[
\F=\{a,c, \{a,b\}, \{\{a,b\},\{a,c\}\}\}.
\]
We could `complete' $\F$ into a frame by including $b$ and $\{a,c\}$ to obtain
\[
\F=\{a,b,c, \{a,b\}, \{a,c\}, \{\{a,b\},\{a,c\}\}\}.
\]
\end{remark}

\begin{remark}\label{rem:F3-convex}
We can refer to the elements of $\F$ as $\F$-\emph{schemas} rather than merely $\F$-\emph{pre-schemas} since Axiom (F3) ensures convexity.  Indeed, if $\sigma\in\mathcal{F}$ were not convex, there would be some vertex $v$ not in $\At(\sigma)$ but in some prerequisite chain between two vertices in $\At(\sigma)$.  Since $v\in\F$ by (F1), we thus have in $\F$ the cycle $\sigma\prec_\F v\prec_\F \sigma$, contradicting (via (F3)) that $\F$ was a frame.
\end{remark}

\begin{figure}[!ht]
\centering
\includegraphics[width=\linewidth,keepaspectratio]{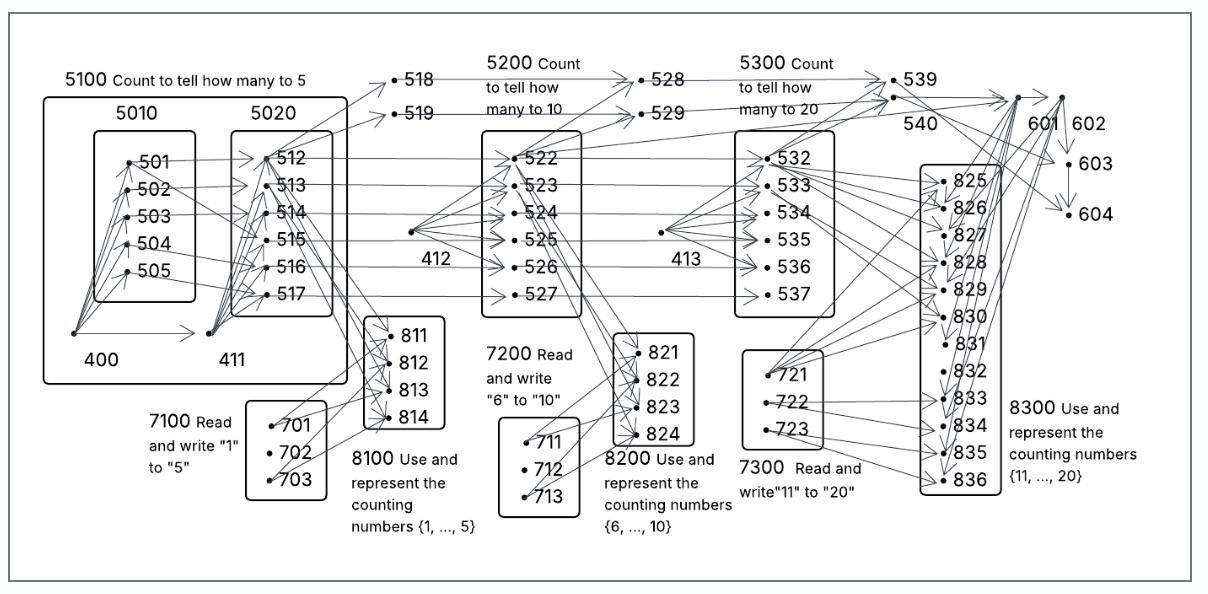}
\caption{Frame for Counting to 20}\label{Fig:Count20}
\end{figure}

Axiom (F3) is clearly the most substantial one to check in practice, asking for a global acyclicity condition that can't be verified locally. Figure \ref{Fig:Count20}, for example, contains an example of a frame involving knowledge components related to counting to 20.  We can see by inspection that not only is the underlying digraph of vertices and edges acyclic, but there is also no cycle amongst the enclosing schemas (with ordering given by Definition \ref{def:PreSchRelation}).  

For a graph containing hundreds of thousands of vertices that cannot easily be checked by inspection, we need criteria that will guarantee acyclicity.  To this end, we will describe ways of building up frames that guarantee acyclicity. 

\subsection{Quotients}
\begin{figure}[!ht]
\centering
\includegraphics[width=\linewidth,keepaspectratio]{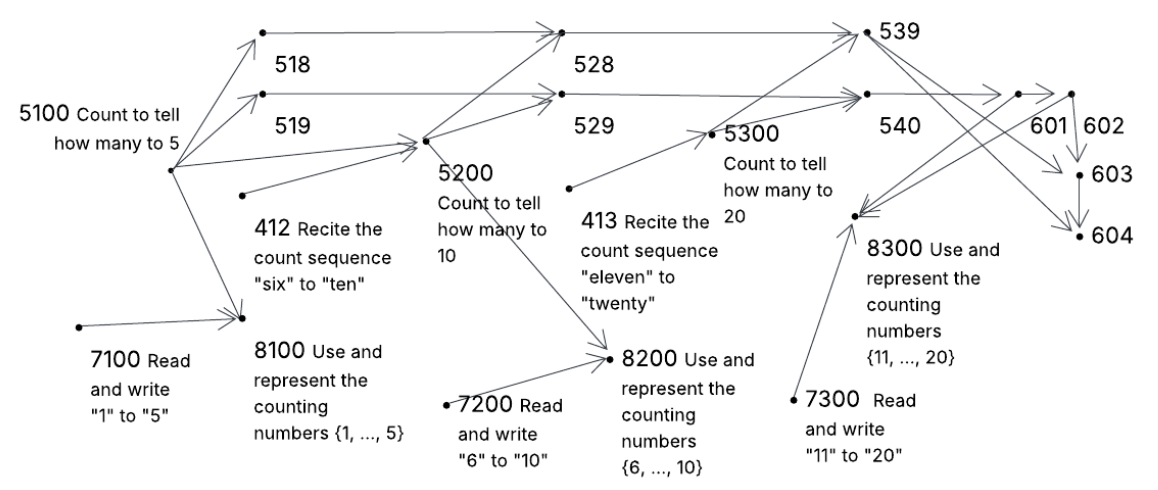}
\caption{Quotient Frame for Counting to 20}\label{Fig:Count20Collapsed}
\end{figure}

Recall that we seek to model, among other phenomena, a sequence of point-in-time knowledge states that reflect learning; we approach this by describing a sequence of changes to a knowledge frame.  In mathematical terms, this is accomplished by collapsing down (quotienting) all of the vertices in a schema's atom-set to form a single vertex.  Returning again to Figure \ref{Fig:Count20}, for example, once a student has mastered counting to 5, it is unnecessary to continue distinguishing the dozen or so knowledge components inside of the schema labeled 5100, and that student's knowledge state can be more simply represented by a frame having the single vertex labeled 5100 in place of that whole set.  If the student continues to learn, they might collapse all of the multi-atom schemas in Figure \ref{Fig:Count20} to achieve a knowledge state better modeled by Figure \ref{Fig:Count20Collapsed}.

We quotient a frame $\F$ by an $\F$-schema $\sigma$ by collapsing its entire atom set to a single new vertex $[\sigma]$. The result is the new frame $\mathcal{F}/\sigma$.  To begin, we recall how to quotient DAGs by convex subsets of vertices.

\begin{definition}[Quotient graph]
\label{def:DAGQuotient}
Let $G=(V,E)$ be a DAG and let
$S\subseteq V$ be a nonempty convex set. Define
 $q_S:V\longrightarrow
V'=(V\setminus S)\cup\{[S]\}$
by
\[
q_S(v)=
\begin{cases}
[S], & v\in S,\\
v, & v\notin S.
\end{cases}
\]
The \emph{quotient graph} $G/S$ is the graph with vertex set $V'$ and edge set 
\[
E'=\bigl\{
(q_S(u),q_S(v)):
(u,v)\in E,\ q_S(u)\ne q_S(v)
\bigr\}.
\]
Let $\prec'$ denote the precedence relation on $G/S$.
\end{definition}
\noindent That is, the quotient map $q_S$ identifies the vertices of $S$ to a single vertex $[S]$ and discards any resulting loops.

\begin{lemma}
\label{lem:convex-quotient-dag}
If $G$ is a DAG and $S\subseteq V$ is convex, then $G/S$ is a DAG.
\end{lemma}

\begin{proof}
Suppose $G/S$ contained a cycle.  Since $G$ itself was acyclic, such a cycle must pass through the vertex $[S]$.  Write a minimal-length such cycle as
\[
[S]\to v_1\to v_2\to \cdots\to v_n\to [S]
\]
for vertices $v_i\in G-S$.  In $G$ this must have come from a path 
\[
s\to v_1\to v_2\cdots\to v_n\to s'
\]
for some $s,s'\in S$.  But by convexity of $S$, this would imply that each $v_i\in S$, giving a contradiction.
\end{proof}

We now extend this construction to schemas and frames -- to quotient a frame $\F$ by a schema $\sigma$ roughly means to quotient $G$, its underlying DAG, by $\At(\sigma)$, and then update the schemas in $\F$ by recursively replacing instances of $\sigma$ with $[\sigma]$.  First, we describe the quotient of a pre-schema by a schema, extending the graph-theoretic map $q_S$ to a schema-theoretic map $\pi_\sigma$.

\begin{definition}
\label{def:pi-sigma}
Let $\sigma\in \Sch_G$.  We define the quotient map $\pi_\sigma$ on pre-schemas over $G$ by
\[
\pi_\sigma : \PreSch_G \longrightarrow \PreSch_{G/\!\At(\sigma)}
\]
recursively by:
\begin{enumerate}
\item[(i)] If $\tau=v$ is atomic, set
\[
\pi_\sigma(\tau) :=
\begin{cases}
[\sigma], & v\in \At(\sigma),\\
v, & v\notin \At(\sigma).
\end{cases}
\]
\item[(ii)] If $\tau$ is non-atomic, set
\[
\pi_\sigma(\tau) := 
\begin{cases}
[\sigma]&\text{ if $\At(\tau)\subseteq \At(\sigma)$}\\
\bigl\{\, \pi_\sigma(\rho)\ :\ \rho\in\tau \,\bigr\}&\text{ else.}
\end{cases}
\]
\end{enumerate}
We may refer to $\pi_\sigma(\tau)$ as $\tau\bmod{\sigma}$, and frequently identify $[S]$ with $[\sigma]$ when $S=\At(\sigma).$
\end{definition}
\noindent The relationship between $q_S$ and $\pi_\sigma$ is immediate:
\begin{lemma}
\label{lem:atoms-under-quotient}
Let $\sigma\in\Sch_G$ and put
$S=\At(\sigma)$. Then for every
$\tau\in\PreSch_G$,
\[
\At(\pi_\sigma(\tau))
=
q_S(\At(\tau)).
\]
\end{lemma}

\begin{example}
Consider the digraph $G$, the schema $\sigma=\{a,b,c\}$, and the quotient $G/\sigma$ as in Figure \ref{Fig:QuotientSchema}.  
\begin{figure}[!ht]
\centering
\begin{tikzpicture}[xscale=.85,>=Stealth, node distance=2cm]

\node (a1) at (0,0) {$\bullet$};
\node[below=4pt of a1] {$a$};

\node (b1) at (2,0) {$\bullet$};
\node[below=4pt of b1] {$b$};

\node (c1) at (4,0) {$\bullet$};
\node[below=4pt of c1] {$c$};

\node (d1) at (6,0) {$\bullet$};
\node[below=4pt of d1] {$d$};

\node (e1) at (8,0) {$\bullet$};
\node[below=4pt of e1] {$e$};

\node at (4,-1.3) {$G$};

\draw[->] (a1) -- (b1);
\draw[->] (b1) -- (c1);
\draw[->] (c1) -- (d1);
\draw[->] (d1) -- (e1);

\draw[dashed, rounded corners=5pt]  ($(a1)+(-0.6,-0.3)$) rectangle ($(c1)+(0.6,0.3)$);
\node at (2,.6) {$\sigma$};

\node (a2) at (11,0) {$\bullet$};
\node[below=4pt of a2] {$[\sigma]$};

\node (b2) at (13,0) {$\bullet$};
\node[below=4pt of b2] {$d$};

\node (c2) at (15,0) {$\bullet$};
\node[below=4pt of c2] {$e$};
\draw[->] (a2) -- (b2);
\draw[->] (b2) -- (c2);
\node at (13,-1.3) {$G/\sigma$};
\end{tikzpicture}
\caption{A Quotient Schema}\label{Fig:QuotientSchema}
\end{figure}
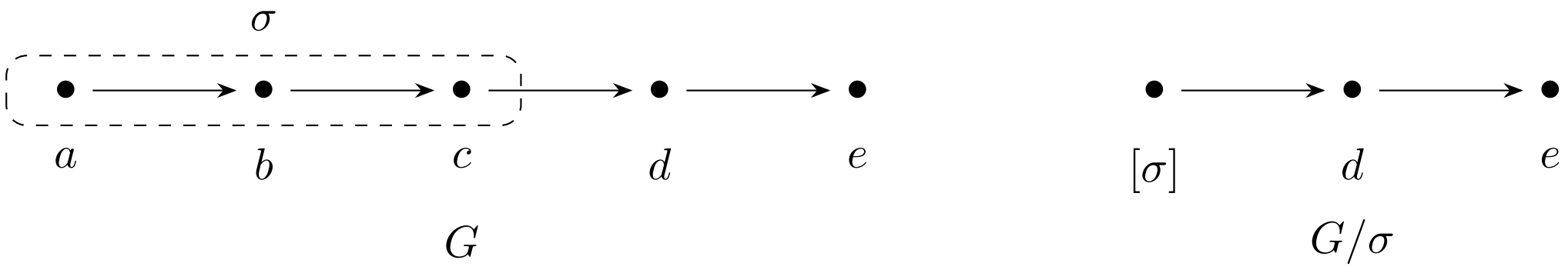

\noindent One verifies from the definition that, for example,
\begin{alignat*}{2}
  \pi_\sigma(\{a,b\}) &= [\sigma]  &\qquad  \pi_\sigma(\{b,c,d\}) &= \{[\sigma],d\} \\
  \pi_\sigma(\{c,d,e\}) &= \{[\sigma],d,e\}      &\qquad  \pi_\sigma(\{a,\{b,c\},\{a,e\}\}) &= \{[\sigma],\{[\sigma],e\}\}
\end{alignat*}
\end{example}

\begin{figure}[!ht]
\centering
\begin{tikzpicture}[scale=.9,>=Stealth, node distance=2cm]

\node (a1) at (0,0) {$\bullet$};
\node[below=5pt of a1] {$a$};

\node (b1) at (2,0) {$\bullet$};
\node[below=4pt of b1] {$b$};

\node (c1) at (4,0) {$\bullet$};
\node[below=4pt of c1] {$c$};

\node (d1) at (6,0) {$\bullet$};
\node[below=4pt of d1] {$d$};

\node at (3,-1.3) {$G$};

\draw[->] (a1) -- (b1);
\draw[->] (c1) -- (d1);

\draw[dashed, rounded corners=10pt] ($(a1)+(-0.6,-0.4)$) -- ++(0,1.4) -- ($(d1)+(.6,1)$) -- ++(0,-1.4) -- ($(d1)+(-.6,-.4)$) -- ++(0,1) -- ++(-4.6,0) -- ++(0,-1) -- cycle;

\draw[dashed, rounded corners=5pt]  ($(b1)+(-0.6,-0.3)$) rectangle ($(c1)+(0.6,0.3)$);
\node at (3,-.1) {$\sigma$};
\node at (3,.75) {$\tau$};

\begin{scope}[shift={(-2,0)}]
\node (a2) at (11,0) {$\bullet$};
\node[below=5pt of a2] {$a$};

\node (b2) at (13,0) {$\bullet$};
\node[below=2pt of b2] {$[\sigma]$};

\node (c2) at (15,0) {$\bullet$};
\node[below=4pt of c2] {$d$};
\draw[->] (a2) -- (b2);
\draw[->] (b2) -- (c2);
\node at (13,-1.3) {$G/\sigma$};

\draw[dashed, rounded corners=5pt] ($(a2)+(-0.6,-0.4)$) -- ++(0,1.4) -- ($(c2)+(.6,1)$) -- ++(0,-1.4) -- ($(c2)+(-.6,-.4)$) -- ++(0,1) -- ++(-2.6,0) -- ++(0,-1) -- cycle;

\node at (13,.8) {$\tau\bmod{\sigma}$};

\end{scope}
\end{tikzpicture}
\caption{Convex Quotients of Schemas need not be Convex}\label{QuotientOops}
\end{figure}
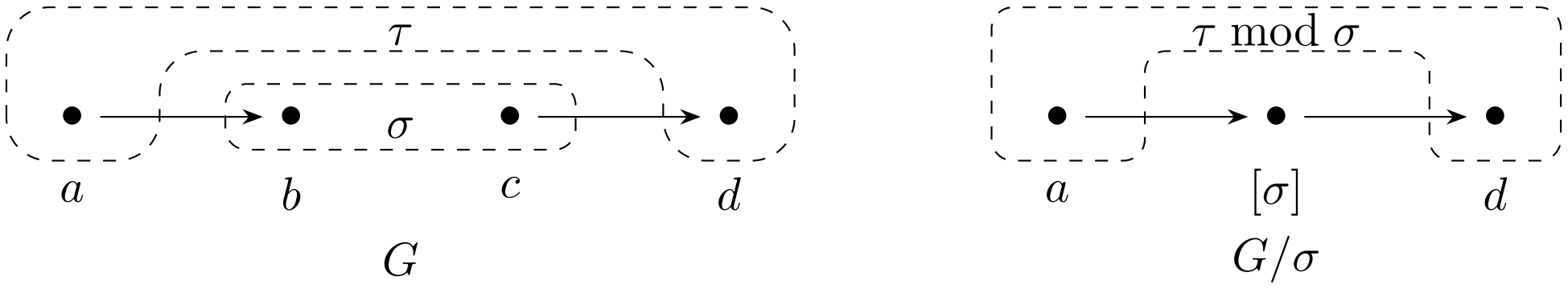

\begin{example}
It is not true that if $\sigma,\tau$ are both schemas (i.e., convex pre-schemas), that so is $\tau\bmod{\sigma}$. 
For example, consider the digraph with vertices $a,b,c,d$ and edges $(a,b)$ and $(c,d)$.  Let $\sigma=\{b,c\}$ and $\tau=\{a,d\}$.  Then $\sigma$ and $\tau$ are vacuously convex, but  $\pi_\sigma(\tau)=\{a,d\}$ is not, as there is the path $a\to [\sigma]\to d$ in $G/\At(\sigma)$ with $a,d\in\tau\bmod{\sigma}$ but $[\sigma]\notin \tau\bmod{\sigma}$.  See Figure \ref{QuotientOops}.
\end{example}

The preceding example shows that a schema can lose its convexity under a quotient by another schema.  The two schemas in that example do not lie in a common frame (exactly as in Example~\ref{Ex:Crossing}, we have $\tau\prec\sigma\prec\tau$), but the same thing can happen inside a frame.

\begin{example}\label{ex:quotient-nonconvex-frame}
Let $G$ have vertices $u,s_1,s_2,x,v$ and edges $(u,s_1)$, $(s_2,x)$, $(x,v)$, and let $\sigma=\{s_1,s_2\}$ and $\tau=\{u,s_1,v\}$.  Both are convex: there is no path between $s_1$ and $s_2$, and none from $u$ or $s_1$ to $v$.  One checks that $\F=\{u,s_1,s_2,x,v,\sigma,\tau\}$ is a frame.  In $G/\At(\sigma)$ there is the path $[\sigma]\to x\to v$, so $\pi_\sigma(\tau)=\{u,[\sigma],v\}$ is not convex.
\end{example}

The quotient $\F/\sigma$ always satisfies (F1) and (F2), so it can fail to be a frame only through (F3).  By the argument of Remark~\ref{rem:F3-convex}, a non-convex image as in Example~\ref{ex:quotient-nonconvex-frame} always produces such a cycle; there, $\pi_\sigma(\tau)\prec x\prec\pi_\sigma(\tau)$.  The converse fails: a quotient can contain a cycle even when every image is convex, as in the following example.

\begin{example}\label{ex:quotient-noncyclic}
Let $G$ be the DAG with $V=\{a,b,c,d,e\}$ and $E=\{(d,b),(e,c)\}$, and consider
the three schemas $\sigma=\{a,b\}$, $\tau=\{a,e\}$, and $\rho=\{c,d\}$.  It is
easy to verify that $\F:=\{a,b,c,d,e,\sigma,\tau,\rho\}$ defines a frame over
$G$.

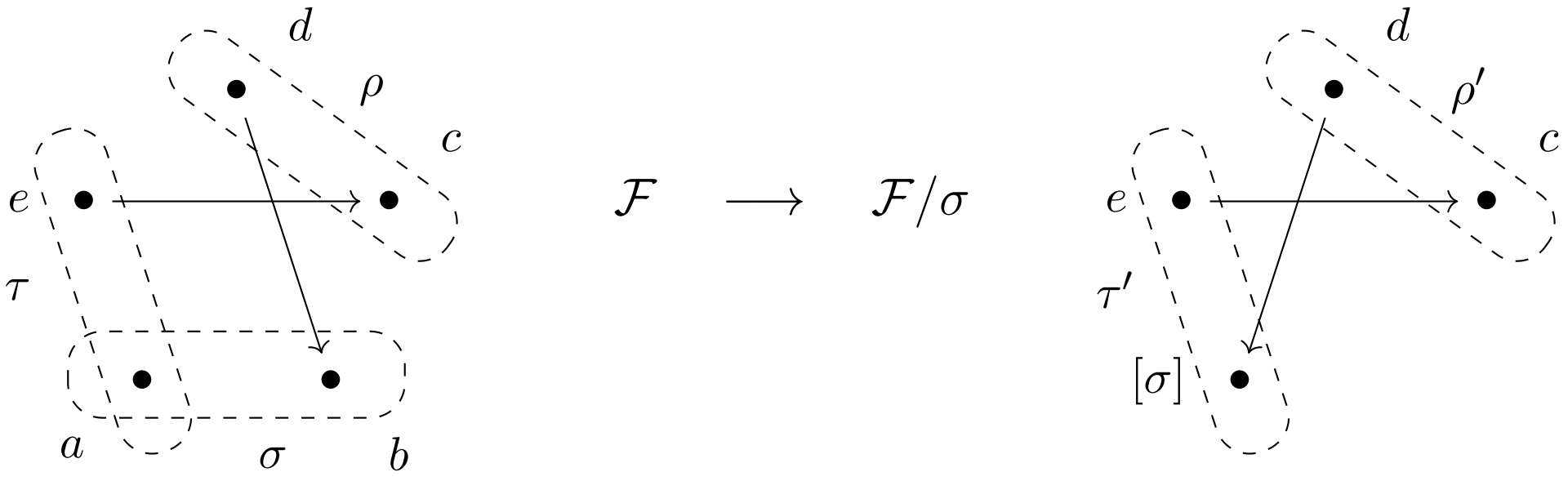
\begin{figure}[!ht]
\begin{tikzpicture}
\begin{scope}[xshift=1in]
\node (c1) at (18:1.3) {$\bullet$};
\node[above right=2pt of c1] {$c$};

\node (d1) at (90:1.3) {$\bullet$};
\node[above right=2pt of d1] {$d$};

\node (e1) at (162:1.3) {$\bullet$};
\node[left=2pt of e1] {$e$};

\node (a1) at (234:1.3) {$\bullet$};
\node[below left=4pt of a1] {$a$};

\node (b1) at (306:1.3) {$\bullet$};
\node[below right=4pt of b1] {$b$};

\draw[dashed, rounded corners=8pt]  ($(a1)+(-0.6,-0.3)$) rectangle ($(b1)+(0.6,0.4)$);

\begin{scope}[rotate=-72]
\draw[dashed, rounded corners=8pt]  ($(234:1.3)+(-0.6,-0.3)$) rectangle ($(306:1.3)+(0.6,0.3)$);
\end{scope}

\begin{scope}[rotate=144]
\draw[dashed, rounded corners=8pt]  ($(234:1.3)+(-0.6,-0.3)$) rectangle ($(306:1.3)+(0.6,0.3)$);
\end{scope}

\node at (-80:1.7) {$\sigma$};
\node at (50:1.7) {$\rho$};
\node at (-170:1.8) {$\tau$};

\draw[->] (d1) -- (b1);
\draw[->] (e1) -- (c1);

\node at (4.5,.4) {\large $\F\quad\longrightarrow \quad\F/\sigma$};
\end{scope}

\begin{scope}[xshift=4.5in]
\node (c2) at (18:1.3) {$\bullet$};
\node[above right=2pt of c2] {$c$};

\node (d2) at (90:1.3) {$\bullet$};
\node[above right=2pt of d2] {$d$};

\node (e2) at (162:1.3) {$\bullet$};
\node[left=2pt of e2] {$e$};

\node (b2) at (234:1.3) {$\bullet$};
\node[left=2pt of b2] {$[\sigma]$};

\draw[->] (d2) -- (b2);
\draw[->] (e2) -- (c2);

\begin{scope}[rotate=-72]
\draw[dashed, rounded corners=8pt]  ($(234:1.3)+(-0.6,-0.3)$) rectangle ($(306:1.3)+(0.6,0.3)$);
\end{scope}

\begin{scope}[rotate=144]
\draw[dashed, rounded corners=8pt]  ($(234:1.3)+(-0.6,-0.3)$) rectangle ($(306:1.3)+(0.6,0.3)$);
\end{scope}

\node at (50:1.7) {$\rho'$};
\node at (-170:1.8) {$\tau'$};

\end{scope}
\end{tikzpicture}
\caption{Quotients of frames need not be frames}\label{Fig:QuotientFrame}
\end{figure}

In Figure \ref{Fig:QuotientFrame} we see the result of quotienting $\F$ by
$\sigma$.  We have $\tau'=\pi_\sigma(\tau)=\{[\sigma],e\}$ and
$\rho'=\pi_\sigma(\rho)=\{c,d\}$, and as in Example \ref{Ex:Crossing}, we have
$\tau'\prec_{\F/\sigma}\rho'\prec_{\F/\sigma}\tau'$, a cycle in $\F/\sigma$
showing that it is not a frame.
\end{example}

Non-trivial intersections between the schemas, as in the above example, present challenges for the quotient operation more broadly.  For example, when $\sigma$ and $\tau$ properly overlap there is no guarantee that we can meaningfully identify
$(\F/\sigma)/\pi_\sigma(\tau)$ and $(\F/\tau)/\pi_\tau(\sigma)$.  But this
capability is critical for our running example, moving from Figure \ref{Fig:Count20} to Figure \ref{Fig:Count20Collapsed}, as it requires us to be able to simultaneously quotient by a large family of schemas. We resolve this issue by imposing upon our frames a hypothesis that is both readily verified for the frame in Figure \ref{Fig:Count20} and is consistent with interpretations of the model in the contexts in which we wish to use this
machinery.

\begin{definition}\label{def:laminar}
A set of sets $S$ is said to be \emph{laminar} if for all $A,B\in S$, we have
$A\cap B\in \{\emptyset, A, B\}$.  That is, every two sets in $S$ intersect
either trivially or via containment.
\end{definition}

\begin{definition}\label{def:knowledge_frame}
A frame $\mathcal{F}$ is called a \emph{knowledge frame} if the collection of its
schemas' atom-sets is laminar, i.e. if for all $\sigma,\tau\in\mathcal{F}$,
\[
\At(\sigma)\cap \At(\tau)\neq \varnothing
\quad\Longrightarrow\quad
\At(\sigma)\subseteq \At(\tau)\ \ \text{or}\ \ \At(\tau)\subseteq \At(\sigma).
\]
\end{definition}

\noindent Laminarity rules out both pathologies above.  We first recover
convexity of the quotient images.

\begin{lemma}\label{lemma:ImageOfConvex}
Let $\F$ be a knowledge frame over $G$ and $\sigma\in\F$.  Then for every
$\tau\in\F$, the image $\pi_\sigma(\tau)$ is convex; that is,
$\pi_\sigma(\tau)\in\Sch_{G/\!\At(\sigma)}$.
\end{lemma}

\begin{proof}
Write $S=\At(\sigma)$, $T=\At(\tau)$, and $T'=\At(\pi_\sigma(\tau))$.  If
$T\subseteq S$ then $\pi_\sigma(\tau)=[\sigma]$ is atomic, hence convex; so
assume $T\not\subseteq S$.  To show $\pi_\sigma(\tau)$ is convex, we show that
for any path $P'$ in $G/S$ between vertices $u,v\in T'$, every vertex on $P'$
also lies in $T'$.

If $[S]$ is not on $P'$, then $P'$ is also a path of $G$, and
$u,v\in T'\setminus\{[S]\}=T\setminus S\subseteq T$ by
Lemma~\ref{lem:atoms-under-quotient}.  Since $T$ is convex, every vertex on $P'$
lies in $T$; as none of them is $[S]$, each lies in $T\setminus S\subseteq T'$.

If $[S]$ is on $P'$, lift the edges of $P'$ to edges of $G$ (Definition~\ref{def:DAGQuotient}).  This produces a path $u\to\cdots\to s_1$ in $G$ with $s_1\in S$ when $u\neq[S]$, and a path $s_2\to\cdots\to v$ in $G$ with $s_2\in S$ when $v\neq[S]$.  First, $[S]\in T'$.  This is immediate if $u=[S]$ or $v=[S]$.  Otherwise, if $[S]\notin T'$ then $T\cap S=\varnothing$ and $u,v\in T$ by Lemma~\ref{lem:atoms-under-quotient}, whence $u\prec_G s_1$ and $s_2\prec_G v$ give $\tau\prec_{\PreSch}\sigma$ and $\sigma\prec_{\PreSch}\tau$, contradicting that $\F$ is acyclic.  Thus $T\cap S\neq\varnothing$; by laminarity, together with $T\not\subseteq S$, this forces $S\subseteq T$, and in particular $s_1,s_2\in T$.  All endpoints of the lifted subpaths now lie in $T$, so convexity of $T$ places both subpaths entirely in $T$, and their images lie in $(T\setminus S)\cup\{[S]\}=T'$.
\end{proof}

\begin{definition}\label{def:quotient}
Let $\mathcal{F}$ be a knowledge frame over $G$ and let $\sigma\in\mathcal{F}$.  
Define
\[
\mathcal{F}/\sigma \ :=\ \bigl\{\, \pi_\sigma(\tau)\ :\ \tau\in\mathcal{F}\,\bigr\}
\ \subseteq\ \Sch_{G/\!\At(\sigma)}.
\]
Note that by construction the map $\F\to \F/\sigma$ is surjective.
\end{definition}
\begin{remark}
If $\F$ is a general frame (not necessarily a knowledge frame), the construction of $\F/\sigma$ is still sensible, but without the convexity guarantee of Lemma \ref{lemma:ImageOfConvex}, we only get $\mathcal{F}/\sigma \subseteq\ \PreSch_{G/\!\At(\sigma)}.$
\end{remark}

\noindent Before the main result, we prove a technical result about lifting precedence in $\F/\sigma$ to precedence in $\F$.

\begin{lemma}[Lifting precedence]\label{lem:knowledge-frame-lift}
Let $\F$ be a knowledge frame and $\sigma\in\F$.
For every schema $\tau'$ of $\F/\sigma$, choose
a preimage $\tau\in\F$ under $\pi_\sigma$,
choosing $\tau=\sigma$ when $\tau'=[\sigma]$. If $\alpha'\prec_{\F/\sigma}\beta'$, their chosen
preimages satisfy
\[
\alpha\prec_\F\beta
\qquad\text{or}\qquad
\alpha\prec_\F\sigma\prec_\F\beta.
\]
\end{lemma}

\begin{proof}
Put $S=\At(\sigma)$. By laminarity, the atom
set of each chosen preimage is either disjoint
from $S$ or contains $S$: a schema with atom
set properly contained in $S$ maps to
$[\sigma]$, for which we chose $\sigma$ itself.
Thus each chosen atom set is a union of
fibres of the vertex quotient map
$q\colon V(G)\to V(G/S)$.

By Definition~\ref{def:PreSchRelation}, the precedence
$\alpha'\prec\beta'$ is witnessed by a
directed path in $G/S$ from an atom of
$\alpha'$ to an atom of $\beta'$ not belonging
to $\alpha'$. If this path avoids $[\sigma]$,
it is also a path in $G$ and gives
$\alpha\prec\beta$. Otherwise, the path passes through
$[\sigma]$. Its portions before and after
that vertex lift to paths in $G$ entering
and leaving $S$; these portions need not
meet at the same vertex of $S$. If $[\sigma]\in\At(\alpha')$, the outgoing
portion gives $\alpha\prec\beta$.
If $[\sigma]\notin\At(\alpha')$ but
$[\sigma]\in\At(\beta')$, the incoming
portion gives $\alpha\prec\beta$.
If neither atom set contains $[\sigma]$,
the two portions give $\alpha\prec\sigma$
and $\sigma\prec\beta$, respectively.
These are the claimed alternatives.
\end{proof}

\begin{theorem}\label{thm:knowledge-frame-quotient}
If $\F$ is a knowledge frame over $G$ and
$\sigma\in\F$, then $\F/\sigma$ is a
knowledge frame over $G/\!\At(\sigma)$.
\end{theorem}

\begin{proof}
Convexity of the quotient schemas was
established in Lemma~\ref{lemma:ImageOfConvex}.
The frame axioms (F1) and (F2) follow
directly from the definition of $\pi_\sigma$, as every quotient vertex is the image of an
original vertex, and the non-atomic
constituents of each quotient schema are
images of constituents already in $\F$. To verify laminarity, note the
chosen preimages in
Lemma~\ref{lem:knowledge-frame-lift}
have disjoint or nested atom sets, each
a union of fibres of the vertex quotient
map. Their images therefore remain
disjoint or nested. Finally, a precedence cycle in $\F/\sigma$ would, by Lemma~\ref{lem:knowledge-frame-lift},
lift to a closed precedence walk in $\F$, as
each step lifts either directly or through
$\sigma$, with the same preimage chosen at
every occurrence of a quotient schema.
This would contradict the acyclicity of $\F$.
\end{proof}

As promised, laminarity also addresses the concern that the order in which we quotient by two schemas $\sigma$ and $\tau$ might affect the result.  We check this claim for both possible cases of Definition \ref{def:laminar} -- either that the atom-sets of $\sigma$ and $\tau$ are disjoint, or one is contained in the other -- that the order of quotienting does not matter.  
\begin{remark}
One mild abuse of notation for the rest of the section: When quotienting a knowledge frame $\F$ by two schemas $\sigma$ and $\tau$ in order, one should technically write $(\F/\sigma)/\pi_\sigma(\tau)$ and $(\F/\tau)/\pi_\tau(\sigma)$, but in the laminar case these projections are so trivial that we will simply identify canonically isomorphic constructions and write $(\F/\sigma)/\tau$ and $(\F/\tau)/\sigma$.
\end{remark}

\begin{lemma}
Suppose $\sigma,\tau\in\F$ satisfy $\At(\sigma)\cap \At(\tau)=\varnothing.$ Then 
\[(\F/\sigma)/\tau=(\F/\tau)/\sigma.\]
\end{lemma}

\begin{proof}
Observe first that the graphs over which these frames are defined are the same, as contracting two disjoint convex subsets of vertices commutes: both iterated quotients produce the same graph. On the level of schemas, the maps $\pi_\sigma$ and $\pi_\tau$ act on disjoint collections of atoms and distinct schema elements.  Hence for every
$\rho\in\F$, we have
$\pi_\tau(\pi_\sigma(\rho))=\pi_\sigma(\pi_\tau(\rho)).$
\end{proof}

\noindent Now the case of inclusion:

\begin{lemma}
\label{lem:nested-quotients-absorb}
Let $\sigma,\tau\in\F$ satisfy $\At(\tau)\subseteq \At(\sigma).$
Then
\[
(\F/\sigma)/\tau = \F/\sigma
\quad\text{and}\quad
(\F/\tau)/\sigma = \F/\sigma.
\]
\end{lemma}

\begin{proof}
Since $\At(\tau)\subseteq\At(\sigma)$, contracting $\At(\tau)$ and then
$\At(\sigma)$ yields the same graph as contracting $\At(\sigma)$ alone.
Thus $(G/\At(\tau))/\At(\sigma)$ and $G/\At(\sigma)$ are equal graphs. On schemas, after quotienting by $\sigma$, every atom in $\At(\sigma)$ (and hence every atom in $\At(\tau)$) has already been replaced by the new atomic schema $\{[\sigma]\}$.  Consequently $\pi_\sigma(\tau)$ has the singleton atom set $\{[\sigma]\}$, and applying $\pi_\tau$ produces no further change.  That is, $\pi_\tau(\pi_\sigma(\rho))=\pi_\sigma(\rho).$  The second claim is similar.
\end{proof}

The main result of the section is thus the following foundational result, establishing that the construct of a \emph{knowledge frame} formally encodes our intuition about conceptual development in a mathematically-defensible way that allows the quotient operations we aim to describe.

\begin{definition}
Let $\F$ be a knowledge frame and $\Sigma=\{\sigma_1,\ldots,\sigma_n\}$ any finite set of $\F$-schemas.  By induction and the previous two lemmas, it is sensible to simply define $\F/\Sigma$ to be the successive quotient of $\F$ by the $n$ schemas in $\Sigma$ in any order.
\end{definition}

\begin{theorem}
\label{thm:laminar-quotients}
Let $\F$ be a knowledge frame and $\Sigma$ any finite set of $\F$-schemas.  Then $\F/\Sigma$ is a knowledge frame.
\end{theorem}
\begin{proof}
We induct on $n = |\Sigma|$, with $n=0$ being trivial and the case $n=1$ being  Theorem \ref{thm:knowledge-frame-quotient}. For the inductive step, write $\Sigma = \{\sigma_1, \ldots, \sigma_n\}$ and set
$\Sigma' = \{\sigma_1, \ldots, \sigma_{n-1}\}$.  By the inductive hypothesis, $\mathcal{F}/\Sigma'$ is a knowledge frame, and
$\pi_{\Sigma'}(\sigma_n)$ is a schema of $\mathcal{F}/\Sigma'$ by construction
(Definition~\ref{def:quotient}).  Applying Theorem~\ref{thm:knowledge-frame-quotient} to the knowledge frame $\mathcal{F}/\Sigma'$
and the schema $\pi_{\Sigma'}(\sigma_n)$ shows that
\[
\mathcal{F}/\Sigma \;=\; (\mathcal{F}/\Sigma')/\pi_{\Sigma'}(\sigma_n)
\]
is again a knowledge frame, completing the induction.
\end{proof}

Finally, we now describe the reverse: a construction that expands a single vertex into a schema, splitting its incoming and outgoing edges among the new vertices.  This accommodates the situation in which a knowledge component, previously treated as atomic, is subsequently recognized as decomposable into finer-grained KCs with their own prerequisite structure.  The word ``Living'' in \emph{The Living Map Project} is the recognition that new insights from theories of learning or empirical findings about learning specific concepts or skills may refine existing KCs included in the map into more granular KCs.  It is important that we can update a knowledge frame with this new information rather than rebuilding from scratch.

More specifically, we want to demonstrate the feasibility of replacing a single atomic vertex $v\in V$ with a second knowledge frame $\mathcal{H}$ over some disjoint graph $H$, and then redirect the erstwhile edges from the predecessors and successors of $v$ to knowledge components of $W$ of their own choosing (dictated by the maps $\alpha$ and $\beta$ introduced in the definition below).  

\begin{definition}[Expansion]\label{def:expansion}
Let $\mathcal{F}$ be a knowledge frame over $G = (V, E)$, and let $v \in V$. Let $\mathcal{H}$ be a second knowledge frame over $H=(W, E_H)$ with $W\neq\emptyset$ and $V\cap W=\emptyset$. Let
\[
\alpha\colon \mathrm{pred}_G(v) \to \mathcal{P}(W) - \{\emptyset\}
\qquad \text{and} \qquad
\beta\colon \mathrm{succ}_G(v) \to \mathcal{P}(W) - \{\emptyset\}
\]
be functions assigning to each predecessor and successor of $v$ a nonempty subset of $W$.  Let $G'=(V',E')$ be the directed graph with $V' := (V \setminus \{v\}) \cup W$ and edge set $E'$ obtained from $E$ and $E_H$ by:
\begin{itemize}
\item keeping every edge $u \to w$ in $E$ with $u, w \neq v$;
\item keeping every edge of $E_H$;
\item replacing each edge $u \to v$ in $E$ by edges $u \to w'$
      for each $w' \in \alpha(u)$;
\item replacing each edge $v \to w$ in $E$ by edges $w'' \to w$
      for each $w'' \in \beta(w)$.
\end{itemize}
Define $\varepsilon\colon\PreSch_G\to\PreSch_{G'}$ recursively by
\[
\varepsilon(u)=u\ \ (u\in V\setminus\{v\}),\qquad
\varepsilon(v)=W,\qquad
\varepsilon(\tau)=\{\varepsilon(\rho):\rho\in\tau\}\ \ (\tau\text{ non-atomic}),
\]
where in the middle formula $W$ denotes the pre-schema whose elements are the vertices of $W$.  Thus $\varepsilon(\tau)=\tau$ if $v\notin\At(\tau)$; otherwise $\varepsilon(\tau)$ is obtained from $\tau$ by replacing $v$, wherever it occurs, with the schema $W$, and $\At(\varepsilon(\tau))=(\At(\tau)\setminus\{v\})\cup W$.  The \emph{expansion} of $\mathcal{F}$ at $v$ by $(\mathcal{H}, \alpha, \beta)$ is
\[
\F' \;:=\; \mathcal{H}\;\cup\;\{\varepsilon(\tau):\tau\in\F\}\;\subseteq\;\PreSch_{G'} .
\]
\end{definition}

\begin{example}
Figure \ref{fig:expansion} illustrates the act of expanding a vertex into a schema (in this case, the knowledge frame $\mathcal{H}=\{a,b,c,\sigma_2\}$, whose only non-atomic schema is $\sigma_2$ from Example \ref{ex:FirstExample}).  The specification of $\alpha$ dictates how the edges from $u_1$ and $u_2$ to $v$ should be distributed among the vertices inside $\sigma_2$, and likewise for $\beta$ and the vertices leaving $v$.
\begin{figure}[h]
\centering
\begin{tikzpicture}[
  scale=.9,kc/.style    = {circle, fill=black, inner sep=2.3pt},
  elbl/.style  = {font=\scriptsize, fill=white, inner sep=1.5pt},
  >=Stealth, thick
]


\node[kc, label={above:\small$u_1$}] (u1) at (-.4, 2.5) {};
\node[kc, label={above:\small$u_2$}] (u2) at ( 1.4, 2.5) {};
\node[kc, label={right:\small$v$}]   (v)  at ( 0.5, 0.8) {};
\node[kc, label={below:\small$w_1$}] (w1) at (-0.4,-0.9) {};
\node[kc, label={below:\small$w_2$}] (w2) at ( 1.4,-0.9) {};

\draw[->] (u1) -- (v);
\draw[->] (u2) -- (v);
\draw[->] (v)  -- (w1);
\draw[->] (v)  -- (w2);

\node[font=\small\itshape] at (0.5, -1.9) {$G$};


\draw[->, line width=0.8pt]
    (3.2, 0.8) -- (4.7, 0.8)
    node[midway, above, font=\footnotesize] {expand $v$ to $\mathcal{H}$};

\def\xa{7.2}
\def\xb{9.9}
\def\xc{12.6}

\node[kc, label={above:\small$u_1$}] (u1r) at (\xa, 3.2) {};
\node[kc, label={above:\small$u_2$}] (u2r) at (\xb, 3.2) {};

\draw[rounded corners=7pt, dashed, black!50]
    (6.5, 0.2) rectangle (13.3, 1.8);
\node[] at (13.5, 2) {$\mathcal{H}$};

\node[kc] (a) at (\xa, 1.0) {};
\node[kc] (b) at (\xb, 1.0) {};
\node[kc] (c) at (\xc, 1.0) {};

\draw[->] (a) -- (b);
\draw[->] (b) -- (c);

\node[font=\small] at (\xa - 0.30, 1.40) {$a$};
\node[font=\small] at (\xb + 0.30, 1.40) {$b$};
\node[font=\small] at (\xc - 0.30, 1.40) {$c$};

\node[kc, label={below:\small$w_1$}] (w1r) at (\xb,-1.1) {};
\node[kc, label={below:\small$w_2$}] (w2r) at (\xc,-1.1) {};

\draw[->] (u1r) -- (a)
    node[elbl, pos=0.3, left] {$\alpha(u_1)=\{a,b\}$};
\draw[->] (u1r) -- (b);
\draw[->] (u2r) -- (b)
    node[elbl, pos=0.3, right] {$\alpha(u_2)=\{b\}$};
\draw[->] (b) -- (w1r)
    node[elbl, pos=0.7, right] {$\beta(w_1)=\{b\}$};
\draw[->] (c) -- (w2r)
    node[elbl, pos=0.7, right] {$\beta(w_2)=\{c\}$};

\node[font=\small\itshape] at (9.9, -1.9) {$G'$};

\end{tikzpicture}
\caption{Expansion of a vertex into a schema}\label{fig:expansion}
\end{figure}
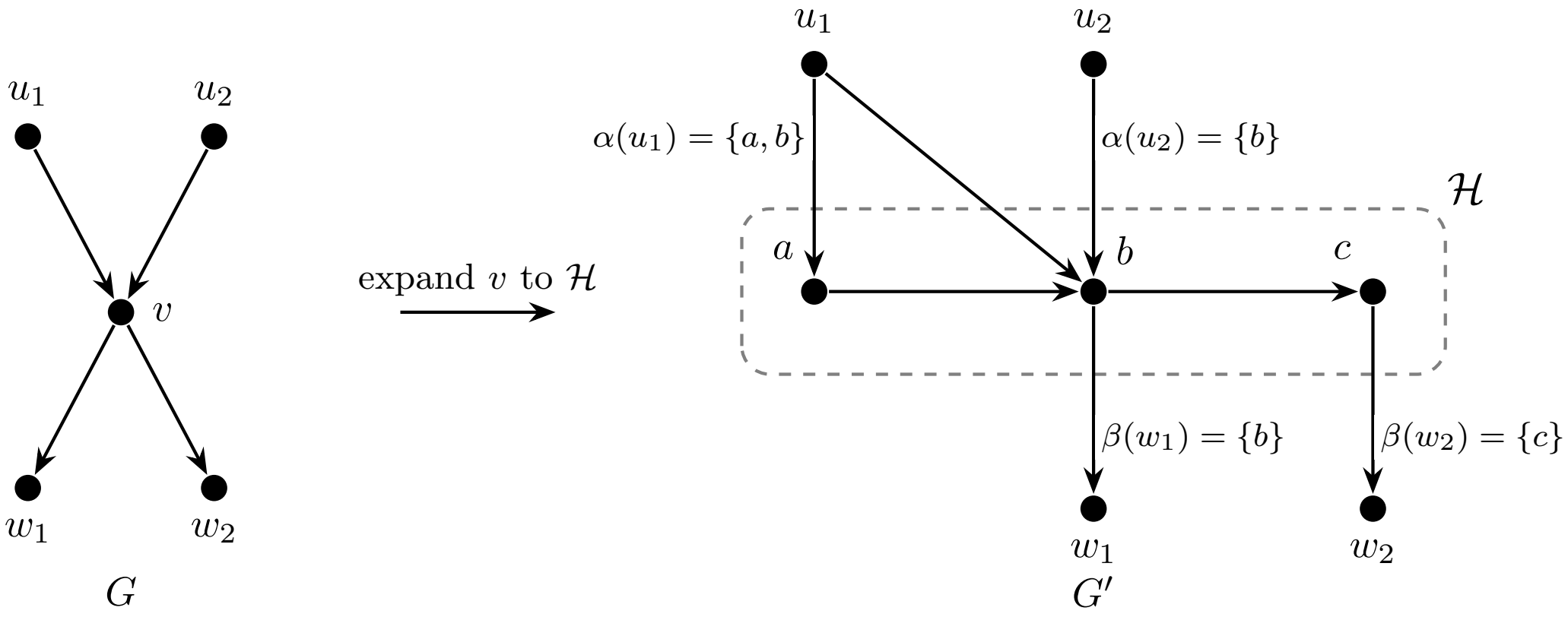
\end{example}

We close the section by verifying that this does indeed produce a new knowledge frame and moreover that it serves as a sort of inverse operation to the quotient operation: quotienting $\F'$ by the schema $\varepsilon(v)$, whose atom-set is all of $W$, returns $\F$, provided $\F$ contains no non-atomic pre-schema with atom-set $\{v\}$.

\begin{theorem}\label{thm:expansion}
In the notation of Definition~\ref{def:expansion}, the frame
$\F'$ is a knowledge frame.
\end{theorem}

\begin{proof}[Proof sketch]
Let $q\colon V'\to V$ collapse $W$ back to $v$ and fix all other vertices. Any directed path in $G'$ that leaves $W$ projects, after
removing repetitions of $v$, to a directed path in $G$. In particular, a path between two vertices of $W$ cannot leave $W$ and return, as  otherwise its image would be a directed cycle through $v$ in $G$. Since $G$ and $H$ are DAGs, it follows that $G'$ is a DAG and $W$ is convex.

Axioms (F1) and (F2) follow directly from
the expansion construction, and laminarity from the observation that the atom sets
of the expanded old schemas are precisely
\[
\At(\varepsilon(\tau))=q^{-1}(\At(\tau)),\qquad \tau\in\F,
\]
while the atom sets of schemas in $\mathcal H$ lie inside $W$.
The former inherit laminarity from $\F$, the latter from
$\mathcal H$, and any set of the former kind is either disjoint from
$W$ or contains all of $W$.

It remains to check acyclicity of precedence among schemas. A precedence step in $\F'$ is witnessed by a path in $G'$. If the witnessing path does not lie entirely in $W$, collapsing $W$ gives a precedence step between the corresponding schemas of $\F$.
The only exception consists of steps witnessed entirely inside $W$,  but these begin at a schema whose atom set is a proper subset of $W$, and their targets have atom sets meeting $W$. Now suppose there were a cycle in $\F'$. If all its steps were of this exceptional kind, the cycle would lie in $\mathcal H$, a
contradiction. Otherwise, each consecutive string of exceptional steps can be absorbed into the preceding nonexceptional step: that
step enters $W$ (and so projects to a step ending at $v$), while the last schema of the string still contains an atom of $W$. After
absorbing all such strings, the cycle projects to a precedence cycle in $\F$, again a contradiction.
\end{proof}

\begin{corollary}\label{cor:expansion-inverse}
Let $\omega\in\F'$ be any schema with $\At(\omega)=W$, for instance
$\omega=\varepsilon(v)$, and identify $[\omega]$ with $v$. Then
$G'/W=G$, regardless of $\alpha$ and $\beta$. If $\F$ contains no
non-atomic pre-schema with atom set $\{v\}$, then
\[
\F'/\omega=\F.
\]
\end{corollary}

\begin{proof}[Proof sketch]
Collapsing $W$ removes the internal edges of $H$ and restores each edge entering or leaving $v$: the sets $\alpha(u)$ and $\beta(u)$ are nonempty, so no original incident edge is lost. All other edges were unchanged. This recovers $G$. Likewise, quotienting by $\omega$ sends every schema of $\mathcal H$
to $v$ and reverses the substitution $v\mapsto W$ in each expanded
schema $\varepsilon(\tau)$. The only obstruction is a non-atomic
schema $\tau$ supported entirely on $\{v\}$: it too would be
collapsed to $v$, losing its nesting. The hypothesis excludes this
case, so $\pi_\omega(\varepsilon(\tau))=\tau$ for every $\tau\in\F$,
and hence $\F'/\omega=\F$.
\end{proof}

\section{Simplicial Complexes, Persistent Homology, and Learning}\label{sec:application}

The infrastructure developed in Section~2 allows us to run many different modeling thought experiments.  As a proof of concept, we begin with one of the primary use cases for which we developed this machinery. Specifically, we wish to model learning as a process in which knowledge components coalesce into higher order knowledge components when a certain level of understanding or skill has been achieved. Future work requires us to specify how empirically-obtained or theoretically-hypothesized learning data can be input into such a model.

Our approach is to attach a simplicial complex to a knowledge frame, equip it with a filtration that models a learner's knowledge acquisition, and describe how tools from algebraic topology and data science (namely, that of persistent homology) could shed light on a student's evolving knowledge state.  A toy example for this approach will be given in Section \ref{sec:proof}.

\subsection{The frame complex}

We begin with a knowledge frame $\mathcal{F}$ (over a directed acyclic graph $G$) modeling an initial target state of understanding: the full collection of knowledge components, their prerequisite relationships, and the schemas that describe how they cohere into higher-order knowledge components. We then build a simplicial complex $K_{\mathcal{F}}$ from this frame in which vertices represent individual knowledge components, edges represent pairwise connections of KCs within a common schema, and higher-dimensional faces represent connections between larger groups of KCs within the schema.  A student who has learned everything in the frame is modeled by the full complex; a student who has learned a portion of the frame is modeled by a sub-complex.

We model the learning process by assigning a time-dependent scalar value to each vertex; the value represents the learner's current understanding of the corresponding knowledge component. As the level of understanding of individual KCs increases over time, pairwise edges between vertices are established.  Once a certain threshold is reached for the edges, higher-dimensional faces are established.  Persistent homology, described below in more detail, allows us to represent metaphorical `holes' in a student's understanding using literal holes in the sense of algebraic topology.  When a student acquires all of the KCs included in a schema $\sigma$ at a sufficient level, the full simplex on $\At(\sigma)$ is present, and one may then choose to replace it by a single point via the quotient $\mathcal{F}/\sigma$. Section~\ref{sec:filtration} describes conditions under which this quotient operation preserves homology.

For the remainder of this section, we assume basic terminology surrounding simplicial complexes, including the terms boundary, dimension/codimension, and homology.  We refer the reader to the survey article \cite{Ghrist} for further reading.

\begin{definition}[Frame complex]\label{def:frame-complex}
Let $\mathcal{F}$ be a frame over $G = (V,E)$.  
The \emph{frame complex} $K_{\mathcal{F}}$ is the abstract simplicial complex 
on vertex set $V$ defined by
\[
K_{\mathcal{F}} \;=\; \bigl\{\, S \subseteq V : S \neq \emptyset \text{ and } 
S \subseteq \At(\sigma) \text{ for some } \sigma \in \mathcal{F} \,\bigr\}.
\]
\end{definition}

\begin{lemma}\label{lem:frame-complex-is-simplicial}
$K_{\mathcal{F}}$ is an abstract simplicial complex.
\end{lemma}

\begin{proof}
Every singleton set $\{v\}$ belongs to $K_{\mathcal{F}}$ by (F1), since $\{v\} \subseteq \At(v)$. If $S \in K_{\mathcal{F}}$ with $S \subseteq \At(\sigma)$, then any nonempty $T \subseteq S$ also satisfies $T \subseteq \At(\sigma)$, so $T \in K_{\mathcal{F}}$.
\end{proof}

Each schema $\sigma \in \mathcal{F}$ contributes 
a $(\lvert\At(\sigma)\rvert - 1)$-simplex together with all of its faces. The maximal simplices of $K_{\mathcal{F}}$ are exactly the atom sets $\At(\sigma)$ that are not properly contained in $\At(\tau)$ for any other $\tau \in \mathcal{F}$.

\begin{example}\label{ex:frame-complex}
Let $G$ have vertices $\{a, b, c, d, e\}$ and edges $\{(a,b),\, (a,c),\, (d,e)\}$, 
and let
\[
\mathcal{F} = \bigl\{a,\, b,\, c,\, d,\, e,\, \{d,e\},\, \{a,b,c\}\bigr\}.
\]
Then $K_{\mathcal{F}}$ has five vertices, four edges 
($\{a,b\}$, $\{a,c\}$, $\{b,c\}$, and $\{d,e\}$), 
and one $2$-simplex (the filled triangle $\{a,b,c\}$).
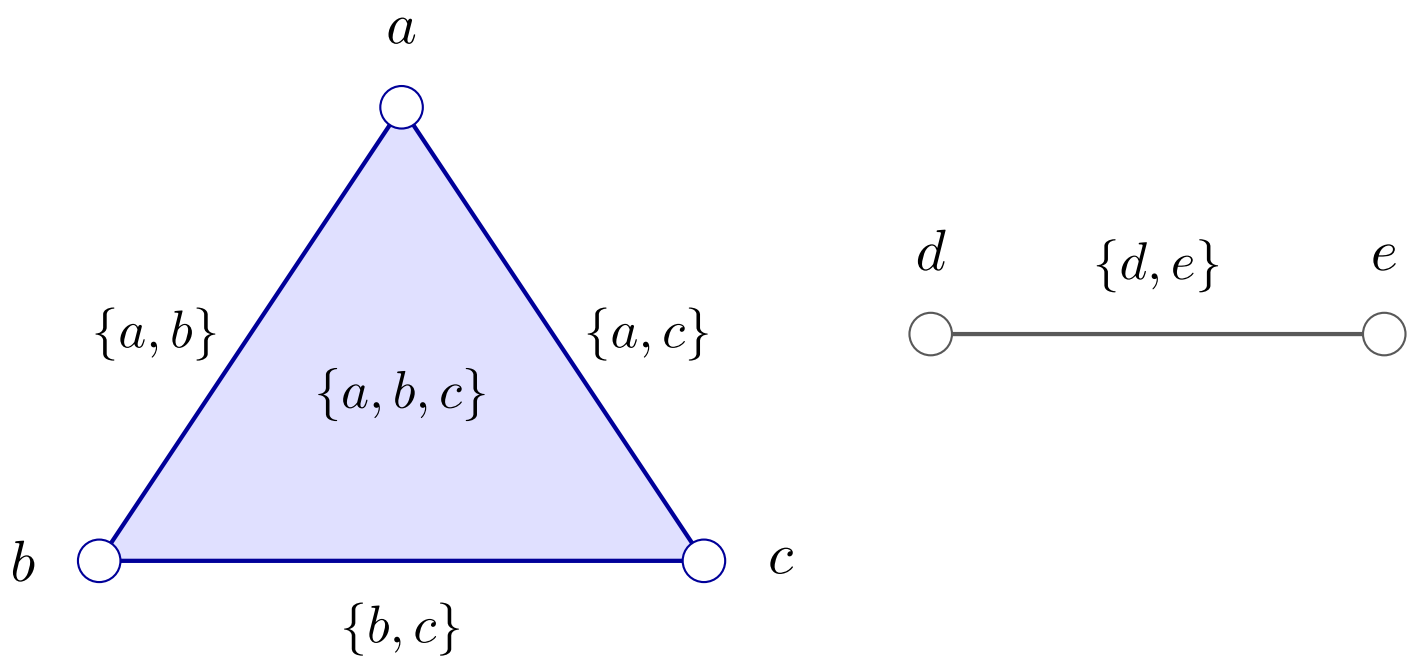
\begin{figure}[h]
\centering
\begin{tikzpicture}[
  vertex/.style={circle, draw, fill=white, inner sep=2pt, minimum size=8pt},
  every label/.style={font=\small}
]

\fill[blue!12] (2,3) -- (0,0) -- (4,0) -- cycle;

\draw[blue!60!black, thick] (2,3) -- (0,0);
\draw[blue!60!black, thick] (2,3) -- (4,0);
\draw[blue!60!black, thick] (0,0) -- (4,0);

\node[vertex, draw=blue!60!black] (a) at (2,3) {};
\node[vertex, draw=blue!60!black] (b) at (0,0) {};
\node[vertex, draw=blue!60!black] (c) at (4,0) {};

\node[above=4pt of a] {$a$};
\node[left=4pt  of b] {$b$};
\node[right=4pt of c] {$c$};

\node[left=2pt]  at ($(a)!0.5!(b)$) {\small$\{a,b\}$};
\node[right=2pt] at ($(a)!0.5!(c)$) {\small$\{a,c\}$};
\node[below=4pt] at ($(b)!0.5!(c)$) {\small$\{b,c\}$};

\node at (2,1.1) {\small$\{a,b,c\}$};

\draw[gray!70!black, thick] (5.5,1.5) -- (8.5,1.5);

\node[vertex, draw=gray!70!black] (d) at (5.5,1.5) {};
\node[vertex, draw=gray!70!black] (e) at (8.5,1.5) {};

\node[above=4pt of d] {$d$};
\node[above=4pt of e] {$e$};

\node[above=4pt] at ($(d)!0.5!(e)$) {\small$\{d,e\}$};

\end{tikzpicture}
\caption{The frame complex $K_{\mathcal{F}}$ of Example~\ref{ex:frame-complex}.}
\label{fig:frame-complex-example}
\end{figure}
\end{example}

\subsection{The mastery filtration}

We model a learner's evolving understanding as a sub-complex of $K_{\mathcal{F}}$ that grows over time.  The core idea is that reaching a ``mastery'' threshold for a parameter that represents a level of understanding for a schema begins at the level of vertices (which correspond to the KCs contained in the schema) and cascades upward through successively higher-dimensional faces in the corresponding simplex.  The parameter that represents understanding of a face will become positive once a fixed threshold has been met for parameters assigned to each of its codimension-one faces. The values of the parameters for vertices will be determined by a so-called \emph{mastery function}.

\begin{definition}[Mastery function]\label{def:mastery-function}
A \emph{mastery function} on a frame $\mathcal{F}$ over $G = (V, E)$ is a function
$\mu \colon V \times [0, \infty) \to [0, 1]$
satisfying, for each $v \in V$:
\begin{enumerate}[(M1)]
\item $\mu(v, 0) = 0$.
\item $t \leq t'$ implies $\mu(v, t) \leq \mu(v, t')$.
\end{enumerate}
We write $\mu_v(t) = \mu(v, t)$ for the mastery of knowledge component $v$ at time $t$.
\end{definition}

\begin{remark}
The first axiom models a learner who has no initial knowledge of the KCs in the frame, and the second axiom indicates that their understanding increases monotonically.  While suitable for our purposes here, it is clear that more sophisticated models would require different axioms, including changes to (M1) to model a student starting with a partial initial understanding, or to (M2) to model learning loss.  
\end{remark}

The mastery function models the growth of a learner's understanding at the vertex level.  To model understanding associated with a higher-dimensional simplex, we define a recursive function on its codimension-one faces.

\begin{definition}\label{def:cascading-weight}
Fix a threshold $\theta \in (0,1)$ and let $\varphi \colon [0,1] \to [0,1]$ 
be the function defined by
\[
\varphi(x) = \frac{\max(0,\; x - \theta)}{1 - \theta}.
\]
The graph of this `ramp function' is piecewise linear, connecting $(0,0)$ to $(\theta,0)$ to $(1,1)$.

\smallskip Now consider a frame $\F$ with mastery function $\mu$. For each simplex $S \in K_{\mathcal{F}}$, 
the \emph{weight} $w_S(t)$ is defined recursively:
\begin{enumerate}[(W1)]
\item If $S = \{v\}$ is a vertex, then $w_S(t) = \mu_v(t)$.
\item If $\dim(S) \geq 1$, then
\[
w_S(t) \;=\; \varphi\Bigl(\,\min_{T}\, w_T(t)\Bigr),
\]
where the minimum is over all codimension-one faces $T$ of $S$.
\end{enumerate}
\end{definition}

The ramp function $\varphi$ has two properties.  First, $\varphi(x) = 0$ for $x \leq \theta$, so a simplex has zero weight until all of its faces have individually exceeded the threshold, and hence does not begin to ``mature'' until its components are in place.
Second, $\varphi$ rescales the interval $[\theta, 1]$ to $[0,1]$,
so that weights at every level of the recursion live in the same range and the recursion can be iterated.
The threshold that the \emph{vertices} of a simplex must clear for it to appear nevertheless grows with its dimension (Lemma~\ref{lem:closed-form} below).

In order to model changes to a student's knowledge states, we now move from a static complex to a time-dependent one, in which components of the complex appear (reflecting the onset of learning) only once their weights become positive.

\begin{definition}\label{def:mastery-filtration}
The \emph{mastery sub-complex} of $K_{\mathcal{F}}$ (relative to $\mu$ and $\theta$) at time $t$ is
\[
L_t \;=\; \bigl\{\, S \in K_{\mathcal{F}} : w_S(t) > 0 \,\bigr\}.
\]
The family $\{L_t\}_{t \geq 0}$ is called the \emph{mastery filtration} of $K_{\mathcal{F}}$ with respect to $\mu$ and $\theta$.
\end{definition}

\begin{lemma}\label{lem:mastery-filtration}
For each $t \geq 0$, $L_t$ is a sub-complex of $K_{\mathcal{F}}$, 
and $t \leq t'$ implies $L_t \subseteq L_{t'}$.
\end{lemma}

\begin{proof}
For a vertex $S$, the face condition is vacuous.  If $S \in L_t$ has positive dimension, then $w_S(t) > 0$, so $\varphi(\min_T w_T(t)) > 0$, 
which requires $\min_T w_T(t) > \theta > 0$ for all codimension-one faces $T$ of $S$.  In particular, $w_T(t) > 0$ for every such $T$, so $T \in L_t$.  Repeating inductively, every face of $S$ belongs to $L_t$. For the filtration property, we show by induction on $\dim(S)$ 
that $w_S$ is monotone nondecreasing in $t$.  The base case $S = \{v\}$ is axiom~(M2).  For $\dim(S) \geq 1$, the inductive hypothesis gives that each $w_T(t)$ is nondecreasing, so $\min_T w_T(t)$ is nondecreasing, and $\varphi$ is nondecreasing.
\end{proof}

\begin{lemma}\label{lem:closed-form}
For every $S\in K_{\mathcal{F}}$ with $\dim S=k$,
\[
w_S(t)=\varphi^{\circ k}\Bigl(\min_{v\in S}\mu_v(t)\Bigr),
\]
where $\varphi^{\circ k}$ denotes the $k$-fold iterate of $\varphi$.  Consequently $S\in L_t$ if and only if $\min_{v\in S}\mu_v(t)>c_k$, where $c_k:=1-(1-\theta)^k$.
\end{lemma}

\begin{proof}
Induct on $k$, the case $k=0$ being (W1).  For $k\ge1$ every vertex of $S$ lies in some codimension-one face $T$, and $\varphi^{\circ(k-1)}$ is nondecreasing, so
\[
\min_T w_T(t)=\min_T\varphi^{\circ(k-1)}\Bigl(\min_{v\in T}\mu_v(t)\Bigr)=\varphi^{\circ(k-1)}\Bigl(\min_{v\in S}\mu_v(t)\Bigr);
\]
now apply (W2).  For the second claim, note that for $y\in[0,1)$ we have $\varphi(x)>y$ if and only if $x>1-(1-\theta)(1-y)$.  Applying this $k$ times starting from $y=0$ shows that $\varphi^{\circ k}(x)>0$ if and only if $x>1-(1-\theta)^k$.
\end{proof}

\noindent Thus $c_1=\theta$ and $c_2=\theta(2-\theta)$, recovering the computation in the following example; with $\theta=0.7$ the first few values are $c_1=0.7$, $c_2=0.91$, $c_3=0.973$.

\begin{example}\label{ex:mastery-narrative}
As a simple example, consider how we might model a student's learning of the KCs in the knowledge frame in Example~\ref{ex:frame-complex} over time.  We choose, say, the threshold value $\theta=0.7$, and unspecified mastery functions $\mu_a, \mu_b, \mu_c, \mu_d, \mu_e$ for the five vertices.

At $t = 0$, all mastery values are zero, and $L_0 = \emptyset$.  As learning proceeds ($t$ increases), the weight associated with each individual vertex increases monotonically, and when $\min(\mu_a(t), \mu_b(t))$ exceeds $0.7$, the edge $\{a,b\}$ appears in the subcomplex $L_t$ with the weight $\varphi(\min(\mu_a, \mu_b)) > 0$, and similarly for the edges $\{a,c\}$ and $\{b,c\}$. Once all three edges are present, the oriented cycle $[a,b]+[b,c]-[a,c]$ represents a nontrivial class in $H_1(L_t;\mathbb{R})$ as long as the triangular face is absent. Finally, as the weights on each vertex continue to increase monotonically, the edge weights $w_{\{a,b\}}$, $w_{\{a,c\}}$, $w_{\{b,c\}}$ increase. When $\min(w_{\{a,b\}}, w_{\{a,c\}}, w_{\{b,c\}})$ exceeds $\theta$, the $2$-simplex $\{a,b,c\}$ appears in $L_t$, filling in the triangle and killing the $H_1$ class. These are precisely the threshold conditions described in Lemma~\ref{lem:closed-form}.
\end{example}

The mastery filtration $\{L_t\}_{t \geq 0}$ is a filtered simplicial complex in the sense of persistent homology and we may compute its persistent homology groups $H_n(t):=H_n(L_t;\mathbb{R})$ in any degree $n\geq 0$ and at any time $t\geq 0$, and ask for the complex's Betti numbers $\beta_n(t):=\dim_{\mathbb{R}}H_n(t)$ as functions of time. The filtered family, with maps induced by inclusions $L_s\hookrightarrow L_t$ for $s\le t$, forms a persistence module in each degree.  Its Betti numbers summarize the model's topological evolution:
\begin{itemize}
    \item In degree 0, $H_0(t)$ tracks connected components at time $t$. Vertices appear as isolated points as the student begins to learn about the individual knowledge components.  As edges appear, components begin to coalesce.  Thus we expect $\beta_0(t)$ to increase initially as students learn about individual components and then begin to decrease over time as components coalesce into higher-order KCs.
\item In degree 1, $H_1(t)$ tracks one-dimensional cycles.  As illustrated in Example~\ref{ex:mastery-narrative}, such a cycle arises when a learner has reached a certain threshold of understanding with pairwise relationships among a group of knowledge components, but has not yet achieved the integrated understanding represented by the corresponding face. We expect $\beta_1(t)$ to therefore rise and fall as students show increasing understanding of related fine-grained KCs that eventually coalesce into a higher-order KC.
\item In degrees $n\geq 2$, the groups $H_n(t)$ admit an analogous interpretation, detecting higher-order structural gaps in the learner's knowledge.  For example, a student might understand each of the six pairwise relationships between four related topics, and the four triangular faces of the corresponding tetrahedron, but not have reached the point where they all coalesce into a complete understanding of the whole structure.  This would be detected by a non-zero value of $\beta_2(t)$ over that time period.
\end{itemize}

In our simulation in Section \ref{sec:proof} we will illustrate these trajectories with explicit graphs.

\subsection{Quotients and simplicial collapse}\label{sec:filtration}

The quotient operation on knowledge frames has a natural counterpart on their associated simplicial complexes.

\begin{proposition}\label{prop:quotient-simplicial-map}
Let $\mathcal{F}$ be a knowledge frame over $G$ and $\sigma \in \mathcal{F}$.  The vertex map $q\colon V\to V(G/\At(\sigma))$, $q(x)=\pi_\sigma(x)$, induces a surjective simplicial map $q_* \colon K_{\mathcal{F}} \to K_{\mathcal{F}/\sigma}$.
\end{proposition}
\begin{proof}
By Lemma~\ref{lem:atoms-under-quotient}, $\At(\pi_\sigma(\tau))=q(\At(\tau))$ for every $\tau\in\F$.  If $S \in K_{\mathcal{F}}$, so $S \subseteq \At(\tau)$ for some $\tau \in \mathcal{F}$, then $q(S) \subseteq \At(\pi_\sigma(\tau))$ with $\pi_\sigma(\tau) \in \mathcal{F}/\sigma$, so $q(S) \in K_{\mathcal{F}/\sigma}$.  Conversely, every simplex of $K_{\F/\sigma}$ lies in some $\At(\pi_\sigma(\tau))=q(\At(\tau))$, and so is $q(S)$ for some $S\subseteq\At(\tau)$.
\end{proof}

We next give a condition under which collapsing a realized schema preserves the topology of the mastery complex and agrees with the mastery filtration on the quotient frame.

\begin{proposition}[Collapsing a realized schema]
\label{prop:maximal-collapse}
Let $\F$ be a knowledge frame, let
$\sigma\in\F$, and put $S=\At(\sigma)$.
Suppose that $S\in L_t$ and that
\[
A\in L_t,\quad A\cap S\ne\varnothing
\quad\Longrightarrow\quad
A\cup S\in L_t.
\]
Let $L'_t$ be the mastery complex of the
quotient frame $\F/\sigma$, where the
new vertex $[\sigma]$ is assigned mastery
value $w_S(t)$. Then the quotient map sends $L_t$
onto $L'_t$ and induces isomorphisms
\[
H_n(L_t;\mathbb R)
\cong H_n(L'_t;\mathbb R)
\]
for every $n\geq 0$.
\end{proposition}

\begin{proof}[Proof sketch]
Choose a vertex $a\in S$. By hypothesis,
every simplex meeting $S$ remains a simplex
when all of $S$ is added. Thus the other
vertices of $S$ may be removed by elementary
simplicial collapses, leaving the quotient
complex with $a$ representing $[\sigma]$.
Since these collapses preserve homology,
so does the quotient. For the filtration, Lemma~\ref{lem:closed-form}
gives the thresholds for simplices before
and after quotienting. Together with our
hypothesis, these show that a simplex appears
in the quotient mastery complex precisely
when it is the image of a simplex in $L_t$.
Hence $q_*(L_t)=L'_t$.
\end{proof}

The hypothesis of Proposition~\ref{prop:maximal-collapse} holds automatically when $\sigma$ is a maximal schema, since no simplex contains both atoms of $\sigma$ and vertices outside it. More generally, it holds whenever the maximal schema containing $\sigma$ has been fully realized. Thus, as a learner masters increasingly complex schemas, the quotient operation provides a way to consolidate knowledge components without changing the homology of the mastery complex.

\section{Proof of Concept}\label{sec:proof}

It would be interesting to know how well these mathematical structures reflect the way students actually learn.  Answering that question will take empirical work, but we can begin with a simple example to see what the model might reveal.  We illustrate the mastery filtration and its persistent homology on a subframe of the Counting to 20 knowledge frame introduced in Figure~\ref{Fig:Count20}, comparing two learners progressing through the same learning trajectory at different rates.

\subsection{The knowledge frame}

\begin{figure}[!ht]
    \centering
    \includegraphics[width=\linewidth]{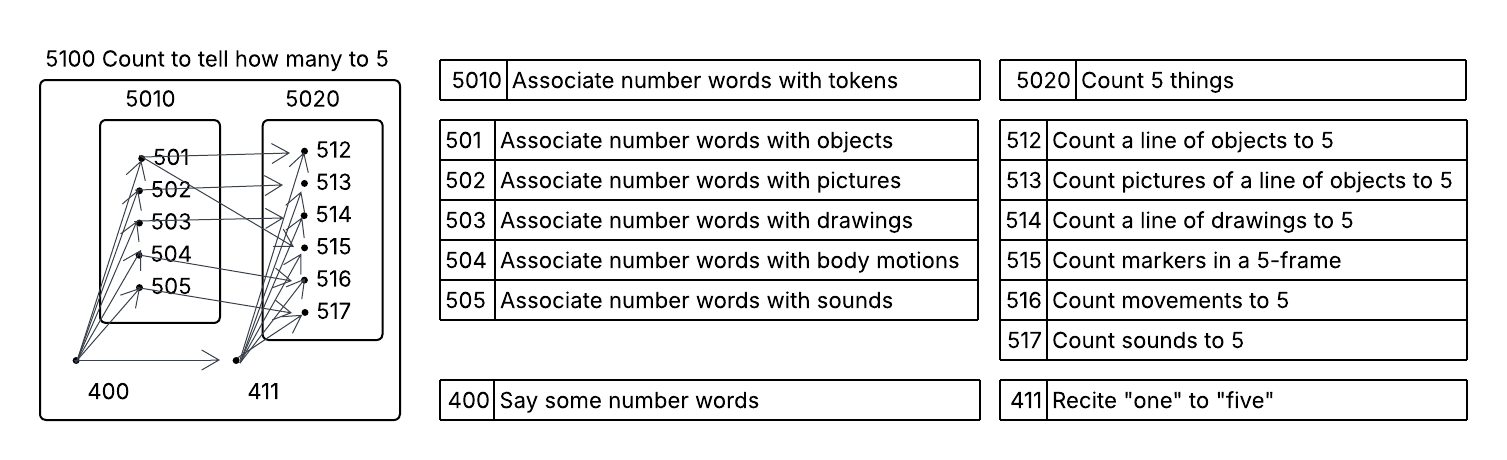}
        \caption{Schema 5100, \emph{Count to tell how many, to 5}}
    \label{fig:schema5100}
\end{figure}
We will work with the knowledge components contained in schema 5100 (Figure \ref{fig:schema5100}), \emph{Count to tell how many, to 5}. To understand what this subframe represents, we describe a well-established learning trajectory that is presented in \cite{LT2} and other references. We know that early math learners first say some number words in contexts involving quantity without knowing the exact magnitudes of the words they say (400). From here they may start to associate number words with objects, pointing at objects and saying number words, but not necessarily in the standard order (501),  or they may learn  to recite the number sequence ``one'' to ``five'' correctly (411). At some point, they both associate number words with objects and correctly recite the count sequence, but may only do this successfully with physical objects. At some point, they can generalize across discrete visual representations like objects, pictures, and drawings as well as temporal events like movements and sounds (5020). When a learner can routinely answer ``How many?'' questions within 5 across these different modalities, we say they can ``count to tell how many to 5'' (5100). 

The vertices in the subframe shown on the left in Figure~\ref{fig:schema5100} represent the KCs shown in the table to the right of the subframe. The directed edges encode dependencies that have been empirically observed and described in the literature on early math learning, for example, associating number words with objects precedes counting 5 objects accurately.  We augment this graph into a knowledge frame by defining three schemas, organized hierarchically as follows:
\begin{itemize}
\item 5010: Associate number words with tokens $\{501, 502, 503, 504, 505\}$
\item 5020: Count 5 things $\{512, 513, 514, 515, 516, 517\}$
\item 5100: Count to tell how many to 5 $\{400, 411, 5010, 5020\}$
\end{itemize}

For the computations below we restrict to the subframe
\[
\F_{5020}:=\{512,513,514,515,516,517,5020\},
\]
whose frame complex is the $5$-simplex on $\At(5020)$; this is the complex drawn in Figures~\ref{fig:StudentA} and~\ref{fig:StudentB}.  This focuses the example on the six KCs the students are learning in this scenario.

\subsection{Modeling student learning}

We envision a scenario where two students reliably associate number words with tokens (5010), and can correctly recite ``one'' to ``five'' (411), but are not yet coordinating those actions to correctly and reliably count 5 tokens in a discrete representation (5020). Both students receive instruction intended to teach them to count tokens in discrete representations, but Student B misses a day of instruction and progresses more slowly afterward. There is a point-in-time assessment of each student's ability to correctly count 5 tokens in a discrete representation every day of instruction.

Each vertex $v$ in 5020 is assigned a time $t=\tau_v$ (measured in weeks) on which instruction intended to develop that KC begins for that student. For example, since $\tau_{512}=0$ for both students, they might be both practicing the count sequence and counting small collections of coins (512) on the first day of instruction. 

The student mastery function for a KC begins growing as soon as $t>\tau_v$. For this simple model, we assume that after learning begins, it grows linearly from 0 to 1 with a slope of $r_v$, which can differ by student based on the student's rate of learning.  In Table \ref{tab:rates} we set some sample values for Students A and B for each vertex in 5020. Since time is in weeks, each additional day of instruction is 0.2 additional weeks. 

Note that the learning rates related to 512 for both students are the same on the first day of instruction, but Student B misses some instruction, and so their learning for 513 is delayed by a day. From that point forward, Student A's learning rates are higher than for Student B. In particular, the time to ``mastery'' for skills addressed in the second week is a single day for Student A, representing a learner who has generalized counting across modalities and can count correctly when new modalities are introduced. Student B's learning times represent a learner who is still working to generalize beyond counting objects and other discrete visual representations to counting temporal events.

\begin{table}[h]
\centering
\small
\begin{tabular}{c|cccccc|cccccc}
& \multicolumn{6}{c|}{\textbf{Student A}}
& \multicolumn{6}{c}{\textbf{Student B}} \\
$v$
  & 512 & 513 & 514 & 515 & 516 & 517 
  & 512 & 513 & 514 & 515 & 516 & 517 \\
\hline
$\tau_v$
  & 0.0 & 0.4 & 0.8 & 1.2 & 1.4 & 1.6
  & 0.0 & 0.6 & 0.8 & 1.2 & 1.4 & 1.6\\
$r_v$
  & 1.6 & 1.6 & 2.0 & 3.5 & 3.5 & 3.5 
  & 1.6 & 1.0 & 1.0 & 1.0 & 0.7 & 0.7 \\\hline
\end{tabular}
\caption{Sample instruction times $\tau_v$ and learning rates $r_v$ for KCs in Schema 5020}
\label{tab:rates}
\end{table}

We will set the threshold $\theta = 0.7$. At $t=0$ the mastery subcomplex associated with 5020 is empty. As instruction proceeds, the vertices start to appear once $\mu_v(t)>0$. We can determine the time $t_v$ when mastery of vertex $v$ occurs from $\tau_v$ and $r_v$ in Table \ref{tab:rates}. Since $\mu_v(t)$ climbs from $0$ to $\theta$ in time $\theta/r_v$, the student reaches mastery for each vertex $v$ in 5020 at $\tau_v+\theta/r_v$. Once a pair of vertices both exceed $\theta$, the edge joining them appears, and once all the edges of a triangle have reached the mastery threshold, its interior face begins to fill in. This continues for higher dimensions as in Definitions~\ref{def:mastery-function} and~\ref{def:cascading-weight}. 

\begin{figure}[!ht]
\centering
\begin{tikzpicture}[scale=.85,
  nd/.style   = {circle, minimum size=5.4mm, inner sep=0pt, font=\tiny, draw, line width=0.4pt},
  mast/.style = {nd, fill=SimplexBlue,    draw=SimplexBlue, text=white},
  prog/.style = {nd, fill=SimplexBlue!18, draw=SimplexBlue, text=black!70},
  idle/.style = {nd, fill=white,          draw=black!30,    text=black!45},
  tgt/.style  = {black!15, line width=0.4pt},
  pres/.style = {SimplexBlue, line width=1.15pt},
  fil/.style  = {SimplexBlue, opacity=0.09},
  gil/.style  = {SimplexBlue, opacity=0.18},
]
  \def\targetedges{512/513,512/514,512/515,512/516,512/517,513/514,513/515,513/516,513/517,514/515,514/516,514/517,515/516,515/517,516/517}

  \begin{scope}[xshift=0.00cm]
    \node[font=\small] at (0,-1.55) {$t=0.4$};
    \foreach \n/\a in {512/0,513/60,514/120,515/180,516/240,517/300} \coordinate (\n) at (\a:1);
    \foreach \a/\b in \targetedges \draw[tgt] (\a)--(\b);
    \foreach \n/\s in {512/prog,513/idle,514/idle,515/idle,516/idle,517/idle} \node[\s] at (\n) {\n};
  \end{scope}

  \begin{scope}[xshift=3.40cm]
    \node[font=\small] at (0,-1.55) {$t=0.8$};
    \foreach \n/\a in {512/0,513/60,514/120,515/180,516/240,517/300} \coordinate (\n) at (\a:1);
    \foreach \a/\b in \targetedges \draw[tgt] (\a)--(\b);
    \foreach \n/\s in {512/mast,513/prog,514/idle,515/idle,516/idle,517/idle} \node[\s] at (\n) {\n};
  \end{scope}

  \begin{scope}[xshift=6.80cm]
    \node[font=\small] at (0,-1.55) {$t=1.2$};
    \foreach \n/\a in {512/0,513/60,514/120,515/180,516/240,517/300} \coordinate (\n) at (\a:1);
    \foreach \a/\b in \targetedges \draw[tgt] (\a)--(\b);
    \foreach \n/\s in {512/mast,513/prog,514/prog,515/idle,516/idle,517/idle} \node[\s] at (\n) {\n};
  \end{scope}

  \begin{scope}[xshift=10.20cm]
    \node[font=\small] at (0,-1.55) {$t=1.6$};
    \foreach \n/\a in {512/0,513/60,514/120,515/180,516/240,517/300} \coordinate (\n) at (\a:1);
    \foreach \a/\b in \targetedges \draw[tgt] (\a)--(\b);
   \foreach \a/\b in {512/513,512/514,513/514} \draw[pres] (\a)--(\b);
    \foreach \n/\s in {512/mast,513/mast,514/mast,515/prog,516/prog,517/idle} \node[\s] at (\n) {\n};
  \end{scope}

  \begin{scope}[xshift=13.60cm]
    \node[font=\small] at (0,-1.55) {$t=2$};
    \foreach \n/\a in {512/0,513/60,514/120,515/180,516/240,517/300} \coordinate (\n) at (\a:1);
    \foreach \a/\b in \targetedges \draw[tgt] (\a)--(\b);
    \foreach \a/\b/\c in {512/513/514} \fill[gil] (\a)--(\b)--(\c)--cycle;
    \foreach \a/\b in {512/513,512/514,513/514,515/512,515/513,515/514} \draw[pres] (\a)--(\b);
    \foreach \n/\s in {512/mast,513/mast,514/mast,515/mast,516/prog,517/prog} \node[\s] at (\n) {\n};
  \end{scope}
\end{tikzpicture}
\caption{Mastery Sub-Complex for Student B at five time points}
\label{fig:StudentB}
\end{figure}
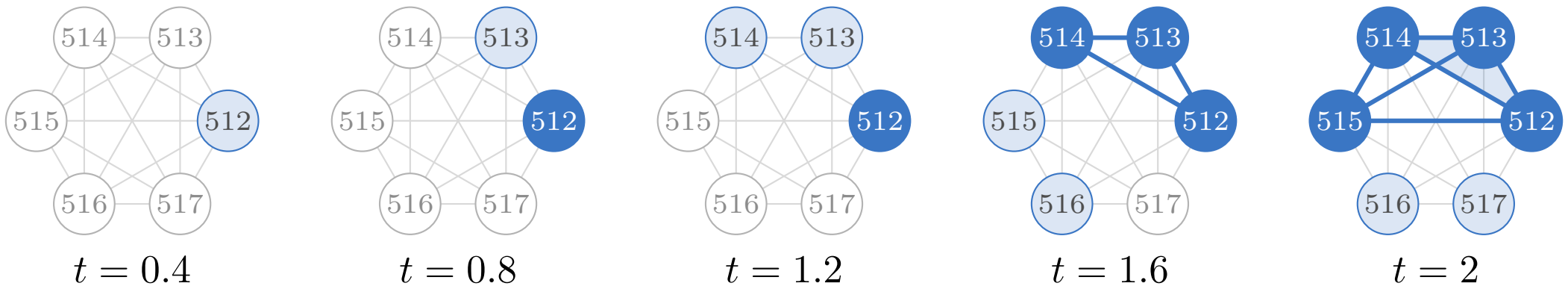

Figures \ref{fig:StudentA} and \ref{fig:StudentB} show the mastery sub-complex for Students A and B, respectively, at 2, 4, 6, 8, and 10 days into instruction.

\begin{figure}[!ht]
\centering
\begin{tikzpicture}[scale=.85,
  nd/.style   = {circle, minimum size=5.4mm, inner sep=0pt, font=\tiny, draw, line width=0.4pt},
  mast/.style = {nd, fill=SimplexBlue,    draw=SimplexBlue, text=white},
  prog/.style = {nd, fill=SimplexBlue!18, draw=SimplexBlue, text=black!70},
  idle/.style = {nd, fill=white,          draw=black!30,    text=black!45},
  tgt/.style  = {black!15, line width=0.4pt},
  pres/.style = {SimplexBlue, line width=1.15pt},
  fil/.style  = {SimplexBlue, opacity=0.09},
]
  \def\targetedges{512/513,512/514,512/515,512/516,512/517,513/514,513/515,513/516,513/517,514/515,514/516,514/517,515/516,515/517,516/517}

  \begin{scope}[xshift=0.00cm]
    \node[font=\small] at (0,-1.55) {$t=0.4$};
    \foreach \n/\a in {512/0,513/60,514/120,515/180,516/240,517/300} \coordinate (\n) at (\a:1);
    \foreach \a/\b in \targetedges \draw[tgt] (\a)--(\b);
    \foreach \n/\s in {512/prog,513/idle,514/idle,515/idle,516/idle,517/idle} \node[\s] at (\n) {\n};
  \end{scope}

  \begin{scope}[xshift=3.40cm]
    \node[font=\small] at (0,-1.55) {$t=0.8$};
    \foreach \n/\a in {512/0,513/60,514/120,515/180,516/240,517/300} \coordinate (\n) at (\a:1);
    \foreach \a/\b in \targetedges \draw[tgt] (\a)--(\b);
    \foreach \n/\s in {512/mast,513/prog,514/idle,515/idle,516/idle,517/idle} \node[\s] at (\n) {\n};
  \end{scope}

  \begin{scope}[xshift=6.80cm]
    \node[font=\small] at (0,-1.55) {$t=1.2$};
    \foreach \n/\a in {512/0,513/60,514/120,515/180,516/240,517/300} \coordinate (\n) at (\a:1);
    \foreach \a/\b in \targetedges \draw[tgt] (\a)--(\b);
    \foreach \a/\b in {512/513,512/514,513/514} \draw[pres] (\a)--(\b);
    \foreach \n/\s in {512/mast,513/mast,514/mast,515/idle,516/idle,517/idle} \node[\s] at (\n) {\n};
  \end{scope}

  \begin{scope}[xshift=10.20cm]
    \node[font=\small] at (0,-1.55) {$t=1.6$};
    \foreach \n/\a in {512/0,513/60,514/120,515/180,516/240,517/300} \coordinate (\n) at (\a:1);
    \foreach \a/\b in \targetedges \draw[tgt] (\a)--(\b);
    \foreach \a/\b/\c in {512/513/514,512/513/515,512/514/515,513/514/515} \fill[fil] (\a)--(\b)--(\c)--cycle;
    \foreach \a/\b in {512/513,512/514,512/515,513/514,513/515,514/515} \draw[pres] (\a)--(\b);
    \foreach \n/\s in {512/mast,513/mast,514/mast,515/mast,516/prog,517/idle} \node[\s] at (\n) {\n};
  \end{scope}

  \begin{scope}[xshift=13.60cm]
    \node[font=\small] at (0,-1.55) {$t=2$};
    \foreach \n/\a in {512/0,513/60,514/120,515/180,516/240,517/300} \coordinate (\n) at (\a:1);
    \foreach \a/\b in \targetedges \draw[tgt] (\a)--(\b);
    \foreach \a/\b/\c in {512/513/514,512/513/515,512/513/516,512/513/517,512/514/515,512/514/516,512/514/517,512/515/516,512/515/517,512/516/517,513/514/515,513/514/516,513/514/517,513/515/516,513/515/517,513/516/517,514/515/516,514/515/517,514/516/517,515/516/517} \fill[fil] (\a)--(\b)--(\c)--cycle;
    \foreach \a/\b in {512/513,512/514,512/515,512/516,512/517,513/514,513/515,513/516,513/517,514/515,514/516,514/517,515/516,515/517,516/517} \draw[pres] (\a)--(\b);
    \foreach \n/\s in {512/mast,513/mast,514/mast,515/mast,516/mast,517/mast} \node[\s] at (\n) {\n};
  \end{scope}
\end{tikzpicture}
\caption{Mastery Sub-Complex for Student A at five time points}
\label{fig:StudentA}
\end{figure}
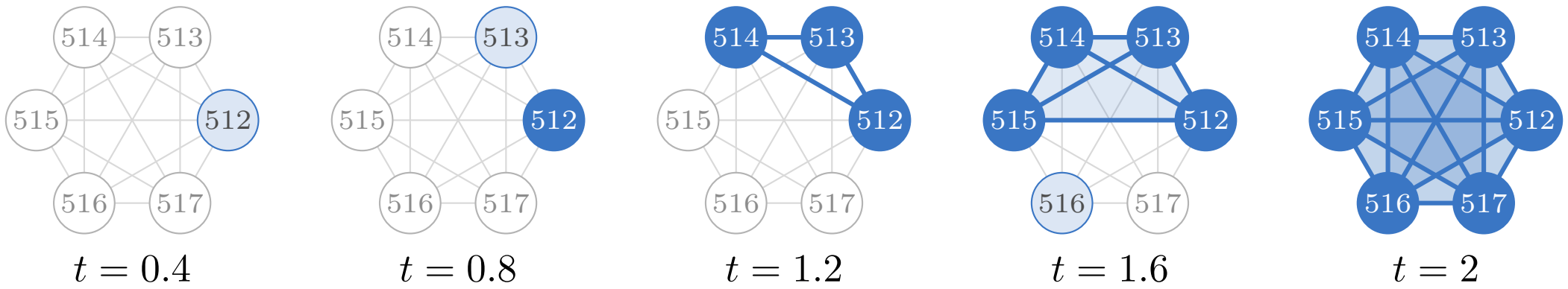

\subsection{Topological Data Analysis of Learning}\label{sec:homology-data}

The construction above produces a single mathematical object for each student: a filtered simplicial complex $\{L_t\}_{t\ge 0}$ that begins empty at $t=0$ and grows, as learning occurs, toward the full frame complex $K_{\mathcal F_{5020}}$. We will use the tools of \emph{persistent homology} to produce a numerical characterization of each student's learning. As a filtration evolves,  we can describe the topological features that reflect that evolution. In dimension $0$, we identify the connected pieces of the complex. In dimension $1$, we identify cycles of edges that enclose an unfilled region. For example, in Figure \ref{fig:StudentA} at $t=1.2$, there is a 3-cycle joining 512, 513, and 514 where the enclosed region is empty, and this same cycle appears for Student~B at $t=1.6$. In dimensions~$2$ and above, we identify hollow cavities of that dimension.

Each feature that appears at some stage of the filtration is tagged with a time interval, the time at which it is \emph{born} (first appears in $L_t$) to the time at which it \emph{dies}. A degree-$0$ component dies when an edge connects it to another; a higher-degree hole dies when it is filled in by simplices of the next dimension up. The output is a finite list of birth/death intervals, one per feature, that compresses the entire evolving complex into a handful of numbers that are easily visualized. The standard way to display this list of intervals is the \emph{persistence barcode diagram}.

\begin{figure}[!ht]
\centering
\resizebox{\linewidth}{!}{%
\begin{tikzpicture}[x=1cm,y=1cm, font=\scriptsize]
\fill[black!2] (0.95,2.89) rectangle (13.15,9.02);
\draw[black!65, line width=.45pt] (1.05,2.90) -- (13.05,2.90);
\draw[black!12] (1.0500,2.94) -- (1.0500,8.98);
\draw[black!60] (1.0500,2.90) -- (1.0500,2.84);
\node[anchor=north] at (1.0500,2.80) {0.0};
\draw[black!12] (3.9768,2.94) -- (3.9768,8.98);
\draw[black!60] (3.9768,2.90) -- (3.9768,2.84);
\node[anchor=north] at (3.9768,2.80) {0.5};
\draw[black!12] (6.9037,2.94) -- (6.9037,8.98);
\draw[black!60] (6.9037,2.90) -- (6.9037,2.84);
\node[anchor=north] at (6.9037,2.80) {1.0};
\draw[black!12] (9.8305,2.94) -- (9.8305,8.98);
\draw[black!60] (9.8305,2.90) -- (9.8305,2.84);
\node[anchor=north] at (9.8305,2.80) {1.5};
\draw[black!12] (12.7573,2.94) -- (12.7573,8.98);
\draw[black!60] (12.7573,2.90) -- (12.7573,2.84);
\node[anchor=north] at (12.7573,2.80) {2.0};

\node[anchor=east, text=BarHZero] at (0.77,8.420) {$H_0$};
\draw[BarHZero,line width=2.0pt,line cap=round] (3.3915,8.7200) -- (5.9524,8.7200);
\draw[BarHZero,line width=2.0pt,line cap=round] (5.7329,8.5750) -- (7.7817,8.5750);
\draw[BarHZero,line width=2.0pt,line cap=round] (8.0744,8.4300) -- (9.2451,8.4300);
\draw[BarHZero,line width=2.0pt,line cap=round] (9.2451,8.2850) -- (10.4159,8.2850);
\draw[BarHZero,line width=2.0pt,line cap=round] (10.4159,8.1400) -- (11.5866,8.1400);
\draw[black!10] (0.95,7.955) -- (13.15,7.955);
\node[anchor=east, text=BarHOne] at (0.77,7.070) {$H_1$};
\draw[BarHOne,line width=2.0pt,line cap=round] (7.7817,7.6700) -- (8.3963,7.6700);
\draw[BarHOne,line width=2.0pt,line cap=round] (9.2451,7.5380) -- (9.5963,7.5380);
\draw[BarHOne,line width=2.0pt,line cap=round] (9.2451,7.4060) -- (9.5963,7.4060);
\draw[BarHOne,line width=2.0pt,line cap=round] (10.4159,7.2740) -- (10.7671,7.2740);
\draw[BarHOne,line width=2.0pt,line cap=round] (10.4159,7.1420) -- (10.7671,7.1420);
\draw[BarHOne,line width=2.0pt,line cap=round] (10.4159,7.0100) -- (10.7671,7.0100);
\draw[BarHOne,line width=2.0pt,line cap=round] (11.5866,6.8780) -- (11.9378,6.8780);
\draw[BarHOne,line width=2.0pt,line cap=round] (11.5866,6.7460) -- (11.9378,6.7460);
\draw[BarHOne,line width=2.0pt,line cap=round] (11.5866,6.6140) -- (11.9378,6.6140);
\draw[BarHOne,line width=2.0pt,line cap=round] (11.5866,6.4820) -- (11.9378,6.4820);
\draw[black!10] (0.95,6.310) -- (13.15,6.310);
\node[anchor=east, text=BarHTwo] at (0.77,5.560) {$H_2$};
\draw[BarHTwo,line width=2.0pt,line cap=round] (9.5963,6.1600) -- (9.7017,6.1600);
\draw[BarHTwo,line width=2.0pt,line cap=round] (10.7671,6.0280) -- (10.8724,6.0280);
\draw[BarHTwo,line width=2.0pt,line cap=round] (10.7671,5.8960) -- (10.8724,5.8960);
\draw[BarHTwo,line width=2.0pt,line cap=round] (10.7671,5.7640) -- (10.8724,5.7640);
\draw[BarHTwo,line width=2.0pt,line cap=round] (11.9378,5.6320) -- (12.0432,5.6320);
\draw[BarHTwo,line width=2.0pt,line cap=round] (11.9378,5.5000) -- (12.0432,5.5000);
\draw[BarHTwo,line width=2.0pt,line cap=round] (11.9378,5.3680) -- (12.0432,5.3680);
\draw[BarHTwo,line width=2.0pt,line cap=round] (11.9378,5.2360) -- (12.0432,5.2360);
\draw[BarHTwo,line width=2.0pt,line cap=round] (11.9378,5.1040) -- (12.0432,5.1040);
\draw[BarHTwo,line width=2.0pt,line cap=round] (11.9378,4.9720) -- (12.0432,4.9720);
\draw[black!10] (0.95,4.800) -- (13.15,4.800);
\node[anchor=east, text=BarHThree] at (0.77,4.280) {$H_3$};
\draw[BarHThree,line width=2.0pt,line cap=round] (10.8724,4.6300) -- (10.9040,4.6300);
\draw[BarHThree,line width=2.0pt,line cap=round] (12.0432,4.4580) -- (12.0748,4.4580);
\draw[BarHThree,line width=2.0pt,line cap=round] (12.0432,4.2860) -- (12.0748,4.2860);
\draw[BarHThree,line width=2.0pt,line cap=round] (12.0432,4.1140) -- (12.0748,4.1140);
\draw[BarHThree,line width=2.0pt,line cap=round] (12.0432,3.9420) -- (12.0748,3.9420);
\draw[black!10] (0.95,3.730) -- (13.15,3.730);
\node[anchor=east, text=BarHFour] at (0.77,3.420) {$H_4$};
\draw[BarHFour,line width=2.0pt,line cap=round] (12.0748,3.4200) -- (12.0843,3.4200);
\draw[black!35] (0.95,0.10) rectangle (13.15,2.36);
\node[anchor=west, font=\small] at (1.18,2.11) {Magnified late intervals: $t\in[1.868,1.889]$};
\node[anchor=east,text=BarHThree] at (1.80,1.38) {$H_3$};
\node[anchor=east,text=BarHFour] at (1.80,0.66) {$H_4$};
\draw[BarHThree,line width=2.8pt,line cap=round] (7.2619,1.6200) -- (10.1033,1.6200);
\draw[BarHThree,line width=2.8pt,line cap=round] (7.2619,1.4600) -- (10.1033,1.4600);
\draw[BarHThree,line width=2.8pt,line cap=round] (7.2619,1.3000) -- (10.1033,1.3000);
\draw[BarHThree,line width=2.8pt,line cap=round] (7.2619,1.1400) -- (10.1033,1.1400);
\draw[BarHFour,line width=3.8pt,line cap=round] (10.1033,0.66) -- (10.9558,0.66);
\draw[black!25,densely dashed] (7.2619,0.50) -- (7.2619,1.84);
\node[anchor=north,font=\tiny] at (7.2619,0.43) {1.8780};
\draw[black!25,densely dashed] (10.1033,0.50) -- (10.1033,1.84);
\node[anchor=north,font=\tiny] at (10.1033,0.43) {1.8834};
\draw[black!25,densely dashed] (10.9558,0.50) -- (10.9558,1.84);
\node[anchor=north,font=\tiny] at (10.9558,0.43) {1.8850};
\end{tikzpicture}%
}
\caption{Finite persistence barcode for Student A, calculated from Table~\ref{tab:rates}.}
\label{fig:barcodeA}
\end{figure}
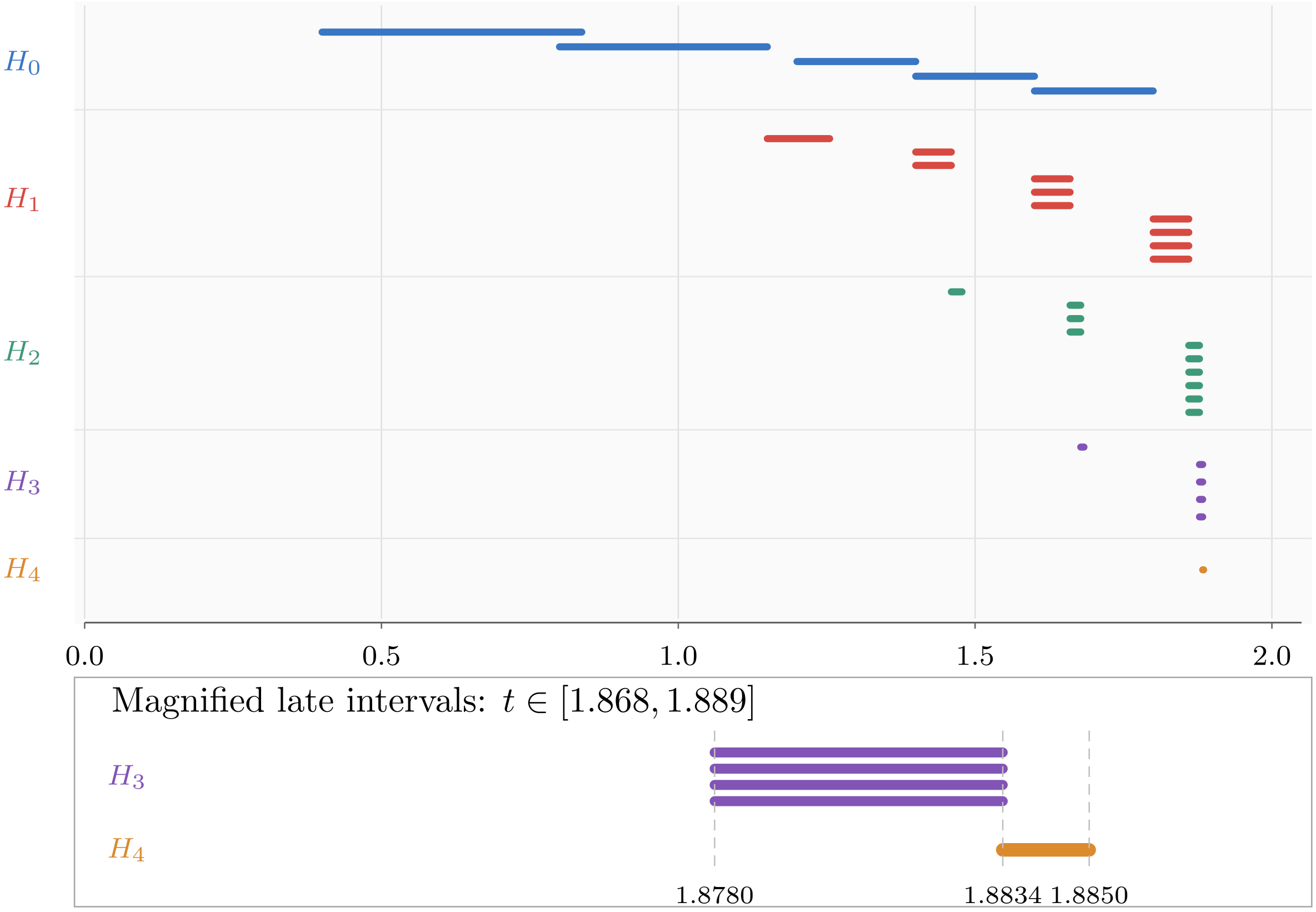
 Each topological feature is represented by a single horizontal bar: its left endpoint marks the birth time, its right endpoint the death time, and so its length measures how long the feature persists. Bars are grouped and colored by dimension ($H_0$ in blue, $H_1$ in red, $H_2$ in green, $H_3$ in purple, and $H_4$ in orange) and stacked within each group in order of birth. The blue bars record vertices forming and then connecting with other vertices as the edge between them forms. Each red bar is a transient ``hole in understanding'' represented by an unfilled cycle. The green, purple, and orange bars are the analogous higher-dimensional holes.  The inset in each barcode expands the shortest intervals for visibility. The barcode diagram for Student A is shown in Figure~\ref{fig:barcodeA}. Note that the cycle observed in Figure \ref{fig:StudentA} at $t=1.2$ and in Figure \ref{fig:StudentB} at $t=1.6$ is reflected in the respective barcode diagram as the first red bar on the left.

The diagnostic power of these tools is clearest when comparing two students with different learning profiles. For Student A, all holes at every dimension have been filled in by the end of two weeks of learning. However, Student B, who missed a day of instruction and progressed more slowly through the learning trajectory after that, hasn't even consolidated the KCs in 5020 into a single connected component and shows 1-dimensional holes in understanding at the end of week 2. At their pace of learning, they would need an additional week or more of instruction to fill in the holes at every dimension.

\begin{figure}[!ht]
\centering
\resizebox{\linewidth}{!}{%
\begin{tikzpicture}[x=1cm,y=1cm, font=\scriptsize]
\fill[black!2] (0.95,2.89) rectangle (13.15,9.02);
\draw[black!65, line width=.45pt] (1.05,2.90) -- (13.05,2.90);
\draw[black!12] (1.0500,2.94) -- (1.0500,8.98);
\draw[black!60] (1.0500,2.90) -- (1.0500,2.84);
\node[anchor=north] at (1.0500,2.80) {0.0};
\draw[black!12] (3.0108,2.94) -- (3.0108,8.98);
\draw[black!60] (3.0108,2.90) -- (3.0108,2.84);
\node[anchor=north] at (3.0108,2.80) {0.5};
\draw[black!12] (4.9716,2.94) -- (4.9716,8.98);
\draw[black!60] (4.9716,2.90) -- (4.9716,2.84);
\node[anchor=north] at (4.9716,2.80) {1.0};
\draw[black!12] (6.9324,2.94) -- (6.9324,8.98);
\draw[black!60] (6.9324,2.90) -- (6.9324,2.84);
\node[anchor=north] at (6.9324,2.80) {1.5};
\draw[black!12] (8.8931,2.94) -- (8.8931,8.98);
\draw[black!60] (8.8931,2.90) -- (8.8931,2.84);
\node[anchor=north] at (8.8931,2.80) {2.0};
\draw[black!12] (10.8539,2.94) -- (10.8539,8.98);
\draw[black!60] (10.8539,2.90) -- (10.8539,2.84);
\node[anchor=north] at (10.8539,2.80) {2.5};
\draw[black!12] (12.8147,2.94) -- (12.8147,8.98);
\draw[black!60] (12.8147,2.90) -- (12.8147,2.84);
\node[anchor=north] at (12.8147,2.80) {3.0};

\node[anchor=east, text=BarHZero] at (0.77,8.420) {$H_0$};
\draw[BarHZero,line width=2.0pt,line cap=round] (3.4029,8.7200) -- (6.1480,8.7200);
\draw[BarHZero,line width=2.0pt,line cap=round] (4.1873,8.5750) -- (6.9324,8.5750);
\draw[BarHZero,line width=2.0pt,line cap=round] (5.7559,8.4300) -- (8.5010,8.4300);
\draw[BarHZero,line width=2.0pt,line cap=round] (6.5402,8.2850) -- (10.4618,8.2850);
\draw[BarHZero,line width=2.0pt,line cap=round] (7.3245,8.1400) -- (11.2461,8.1400);
\draw[black!10] (0.95,7.955) -- (13.15,7.955);
\node[anchor=east, text=BarHOne] at (0.77,7.070) {$H_1$};
\draw[BarHOne,line width=2.0pt,line cap=round] (6.9324,7.6700) -- (7.7559,7.6700);
\draw[BarHOne,line width=2.0pt,line cap=round] (8.5010,7.5380) -- (9.3245,7.5380);
\draw[BarHOne,line width=2.0pt,line cap=round] (8.5010,7.4060) -- (9.3245,7.4060);
\draw[BarHOne,line width=2.0pt,line cap=round] (10.4618,7.2740) -- (11.6382,7.2740);
\draw[BarHOne,line width=2.0pt,line cap=round] (10.4618,7.1420) -- (11.6382,7.1420);
\draw[BarHOne,line width=2.0pt,line cap=round] (10.4618,7.0100) -- (11.6382,7.0100);
\draw[BarHOne,line width=2.0pt,line cap=round] (11.2461,6.8780) -- (12.4225,6.8780);
\draw[BarHOne,line width=2.0pt,line cap=round] (11.2461,6.7460) -- (12.4225,6.7460);
\draw[BarHOne,line width=2.0pt,line cap=round] (11.2461,6.6140) -- (12.4225,6.6140);
\draw[BarHOne,line width=2.0pt,line cap=round] (11.2461,6.4820) -- (12.4225,6.4820);
\draw[black!10] (0.95,6.310) -- (13.15,6.310);
\node[anchor=east, text=BarHTwo] at (0.77,5.560) {$H_2$};
\draw[BarHTwo,line width=2.0pt,line cap=round] (9.3245,6.1600) -- (9.5716,6.1600);
\draw[BarHTwo,line width=2.0pt,line cap=round] (11.6382,6.0280) -- (11.9912,6.0280);
\draw[BarHTwo,line width=2.0pt,line cap=round] (11.6382,5.8960) -- (11.9912,5.8960);
\draw[BarHTwo,line width=2.0pt,line cap=round] (11.6382,5.7640) -- (11.9912,5.7640);
\draw[BarHTwo,line width=2.0pt,line cap=round] (12.4225,5.6320) -- (12.7755,5.6320);
\draw[BarHTwo,line width=2.0pt,line cap=round] (12.4225,5.5000) -- (12.7755,5.5000);
\draw[BarHTwo,line width=2.0pt,line cap=round] (12.4225,5.3680) -- (12.7755,5.3680);
\draw[BarHTwo,line width=2.0pt,line cap=round] (12.4225,5.2360) -- (12.7755,5.2360);
\draw[BarHTwo,line width=2.0pt,line cap=round] (12.4225,5.1040) -- (12.7755,5.1040);
\draw[BarHTwo,line width=2.0pt,line cap=round] (12.4225,4.9720) -- (12.7755,4.9720);
\draw[black!10] (0.95,4.800) -- (13.15,4.800);
\node[anchor=east, text=BarHThree] at (0.77,4.280) {$H_3$};
\draw[BarHThree,line width=2.0pt,line cap=round] (11.9912,4.6300) -- (12.0971,4.6300);
\draw[BarHThree,line width=2.0pt,line cap=round] (12.7755,4.4580) -- (12.8814,4.4580);
\draw[BarHThree,line width=2.0pt,line cap=round] (12.7755,4.2860) -- (12.8814,4.2860);
\draw[BarHThree,line width=2.0pt,line cap=round] (12.7755,4.1140) -- (12.8814,4.1140);
\draw[BarHThree,line width=2.0pt,line cap=round] (12.7755,3.9420) -- (12.8814,3.9420);
\draw[black!10] (0.95,3.730) -- (13.15,3.730);
\node[anchor=east, text=BarHFour] at (0.77,3.420) {$H_4$};
\draw[BarHFour,line width=2.0pt,line cap=round] (12.8814,3.4200) -- (12.9131,3.4200);
\draw[black!35] (0.95,0.10) rectangle (13.15,2.36);
\node[anchor=west, font=\small] at (1.18,2.11) {Magnified late intervals: $t\in[2.975,3.038]$};
\node[anchor=east,text=BarHThree] at (1.80,1.38) {$H_3$};
\node[anchor=east,text=BarHFour] at (1.80,0.66) {$H_4$};
\draw[BarHThree,line width=2.8pt,line cap=round] (4.6310,1.6200) -- (9.3667,1.6200);
\draw[BarHThree,line width=2.8pt,line cap=round] (4.6310,1.4600) -- (9.3667,1.4600);
\draw[BarHThree,line width=2.8pt,line cap=round] (4.6310,1.3000) -- (9.3667,1.3000);
\draw[BarHThree,line width=2.8pt,line cap=round] (4.6310,1.1400) -- (9.3667,1.1400);
\draw[BarHFour,line width=3.8pt,line cap=round] (9.3667,0.66) -- (10.7874,0.66);
\draw[black!25,densely dashed] (4.6310,0.50) -- (4.6310,1.84);
\node[anchor=north,font=\tiny] at (4.6310,0.43) {2.9900};
\draw[black!25,densely dashed] (9.3667,0.50) -- (9.3667,1.84);
\node[anchor=north,font=\tiny] at (9.3667,0.43) {3.0170};
\draw[black!25,densely dashed] (10.7874,0.50) -- (10.7874,1.84);
\node[anchor=north,font=\tiny] at (10.7874,0.43) {3.0251};
\end{tikzpicture}%
}
\caption{Finite persistence barcode for Student B, calculated from Table~\ref{tab:rates}}
\label{fig:barcodeB}
\end{figure}
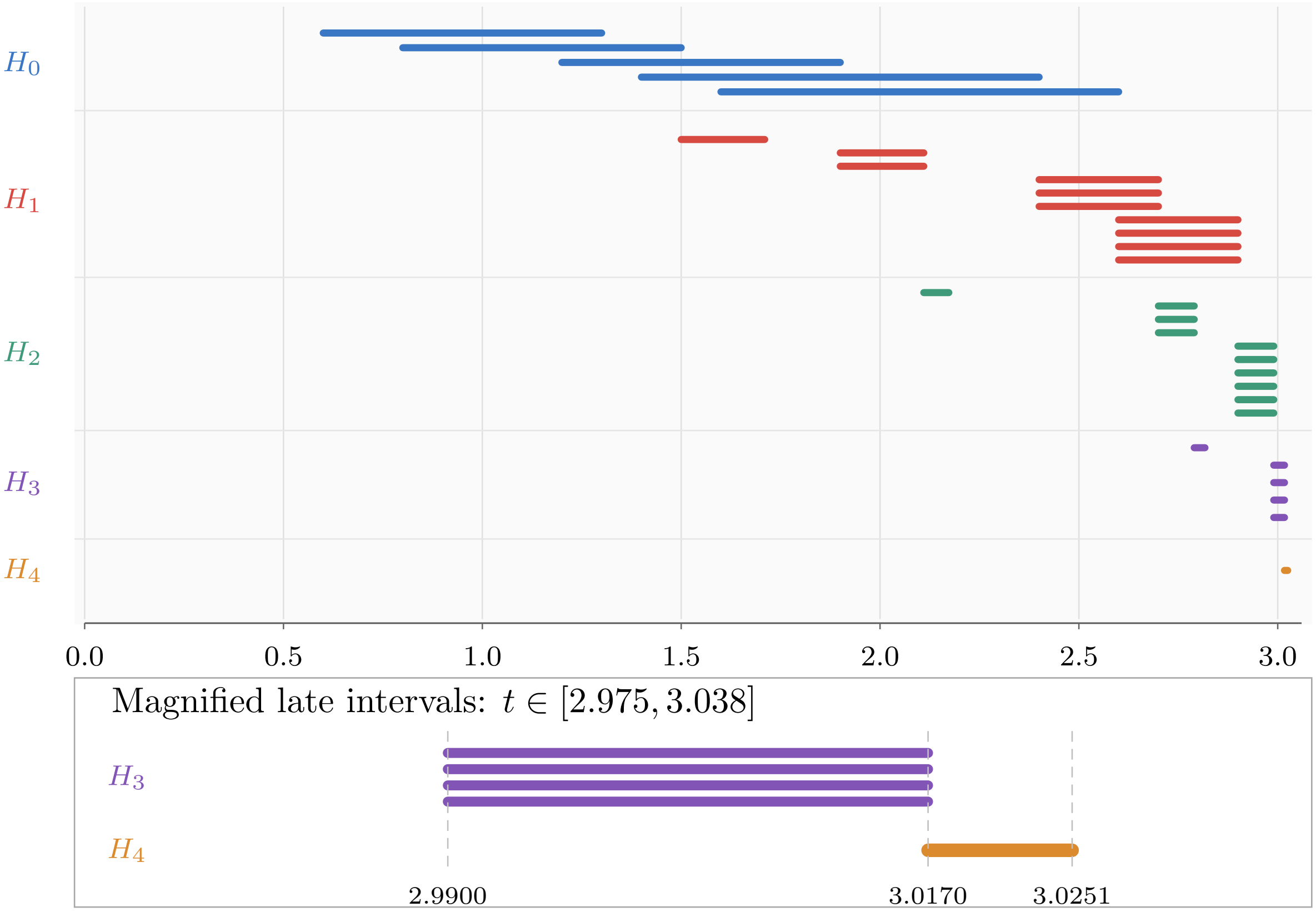

\begin{figure}[!ht]
    \centering
    \includegraphics[width=.9\linewidth]{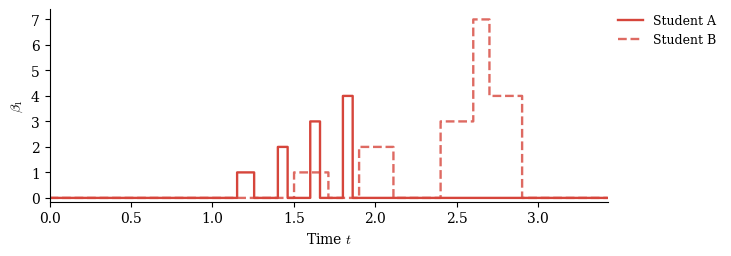}
    \caption{Betti Curves $\beta_1(t)$ for Students A and B}
    \label{fig:betti}
\end{figure}

We can now extract data using common tools from persistent homology.  For example, the \emph{Betti curves} $\beta_n(t):=\dim_{\mathbb{R}} H_n(t)$ track the number of $n$-dimensional features in each learner's barcode.  Figure~\ref{fig:betti} plots $\beta_1(t)$ for both students.  For Student~A the curve is a sequence of brief, tight spikes: as learning progresses, the model reflects partial understanding as an unfilled hole in understanding, which is then filled in as the mastery function reaches the threshold. Student~B's curve tells a different story. The expected holes form later and persist longer before resolving. If instruction had stopped after two weeks, Student~B would have persistent holes in their understanding until additional learning opportunities were presented.

\begin{figure}[!ht]
    \centering
    \includegraphics[width=.6\linewidth]{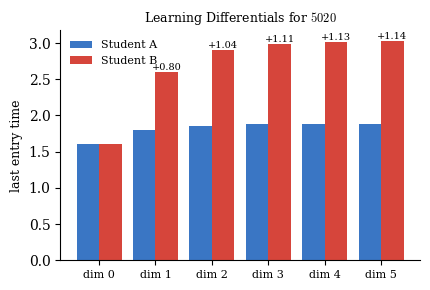}
    \caption{Delay differentials by simplex dimension}
    \label{fig:cascade}
\end{figure}

For each simplex dimension, Figure~\ref{fig:cascade} shows the time at which the last simplex of that dimension appears.  Labels on the red bars indicate the delay between Student~A and Student~B.  The dimension-zero times agree because both students begin learning the final KC, 517, at $t=1.6$.

\subsection{Discussion}

The simple model presented here is meant only to serve as a proof of concept.  For example, it is unlikely that a student's learning grows linearly as a function of instructional time.  In practice, it would be preferable to model a student's evolving understanding by collecting assessment or observational data at regular intervals and creating a mastery filtration based on that information. Another possibility would be to build ``expected mastery functions'' for certain contexts or certain student profiles based on observations of enough students over time. It could be possible to incorporate partial starting knowledge, learning loss, or different patterns of learning rates.  

We believe there is significant potential for using these methods in real-world settings.  In the toy example, the students' different instruction times and learning rates produced noticeably different trajectories.  Identifying the need for targeted intervention for individual students could be automated more effectively using these tools.  An understanding of where the student's delays are coming from and how to quantify them may influence our decisions on when to assess understanding.  It might even be possible to reverse-engineer this pipeline and use formative assessment data to make predictions about which specific KCs need to be addressed for students who have unfinished learning.  Likewise, there is the potential for diagnosing ``holes'' in standards or curriculum, and predicting the impact those holes may have on student learning in other areas.
Extrapolating these ideas to the full scope of \emph{The Living Map Project}, it leaves open the potential for continuously-assigned, very precise micro-interventions.  

We close by remarking that in addition to the high demands of the empirical student assessment data needed to enact this project, there are mathematical and technological challenges as well.  Our example involved only six KCs, while the full Living Map would involve hundreds of thousands or millions.  Computing complete persistence barcodes in such a setting would raise new mathematical and technological questions.  At the level of persistent homology computation, state-of-the-art software (e.g., Ripser~\cite{ripser}, Gudhi~\cite{gudhi}) can handle complexes with millions of simplices in low dimensions, but the computations become expensive in high homological degrees.  Theoretical and algorithmic developments alike will likely be needed to enact this full plan of study.

\end{document}